\documentclass[onefignum,onetabnum]{siamonline250211}

\usepackage{etoolbox}

\usepackage{tex_files/siam-packages}
\usepackage{tex_files/article-macros-technical}
\usepackage{tex_files/thesis-macros-maths}

\usepackage{lipsum}
\usepackage{amsfonts}
\usepackage{graphicx}
\usepackage{epstopdf}
\usepackage{algorithmic}
\ifpdf
  \DeclareGraphicsExtensions{.eps,.pdf,.png,.jpg}
\else
  \DeclareGraphicsExtensions{.eps}
\fi

\usepackage{enumitem}
\setlist[enumerate]{leftmargin=.5in}
\setlist[itemize]{leftmargin=.5in}
\setlist[enumerate,1]{label=\textup{(\roman*)}, ref=(\roman*)}

\newsiamremark{remark}{Remark}
\newsiamremark{hypothesis}{Hypothesis}
\crefname{hypothesis}{Hypothesis}{Hypotheses}
\newsiamthm{claim}{Claim}
\newsiamremark{fact}{Fact}
\crefname{fact}{Fact}{Facts}

\headers{Short title}{Short authors}

\title{Interacting particle systems for discrete-time Kullback--Leibler (KL) control
\thanks{Submitted on
\funding{AT acknowledges NSF award EPCN-2347358. PGM acknowledges AFOSR award FA9550-23-1-0060 and the NSF award 2336137.}
}
}

\author{Anant A. Joshi{\thanks{Coordinated Science Laboratory, University of Illinois Urbana-Champaign}}%
  \hphantom{$^\dagger$}{\thanks{Department of Mechanical Science and Engineering, University of Illinois Urbana-Champaign
(\email{\{anantaj2,shk7,nhovakim,mehtapg\}@illinois.edu})}}
\and Sambhu Karumanchi\footnotemark[3]
\and Naira Hovakimyan\footnotemark[3]
\and Amirhossein Taghvaei\thanks{Department of Aeronautics and Astronautics, University of Washington Seattle (\email{amirtag@uw.edu}).}
\and Prashant G. Mehta\footnotemark[2]\hphantom{$^\dagger$}\footnotemark[3]}

\usepackage{amsopn}

\begin{document}

\maketitle

\begin{abstract}
We consider the discrete-time Kullback--Leibler (KL) control problem, in which the control cost is the KL divergence between the path measures of the controlled and uncontrolled systems.
We extend the discrete-time framework of Ito and Kashima (2022) to dynamics that are only measurable in the state and control, and characterize the value function and the optimal policy by dynamic programming.
The KL control problem is shown to be dual to Bayesian smoothing, wherein, the value function and the optimal policy are expressed in terms of the likelihood and the posterior distribution of the HMM, respectively.
An interacting particle system (IPS) based on the ensemble Rauch--Tung--Striebel smoother is used to sample from the smoothing distribution.
For linear quadratic problems, we show that the mean squared error of the IPS algorithm grows polynomially with the state dimension, whereas that of Model Predictive Path Integral control (MPPI) algorithm grows exponentially. 
\end{abstract}

\begin{keywords}
Keywords
\end{keywords}

\begin{MSCcodes}
68Q25, 68R10, 68U05
\end{MSCcodes}


\section{Introduction}

This paper is concerned with the development and analysis of numerical algorithms for a class of stochastic optimal control problems called \textit{Kullback--Leibler (KL) control} problems~\cite{kashima-2022}. The problem is referred to as such because the control cost is the KL divergence between the path measures of the controlled and the uncontrolled system. 
%

To describe the main idea, consider a discrete-time control system evolving over one time step given by $X_1 = f(X_0,U_0)$, where $\{X_0,X_1\} \subset \R^d$ is the state process, and $U_0 \in \R^m$ is the control (the case of a $T-$step system is presented in Sec.~\ref{sec:kl-control} of the paper). 
We fix a deterministic initial condition $X_0 = x_0$ and let $\rhopi(\cdot)$ denote the probability law of $X_1$ when $U_0 \sim \pi$, where $\pi$ is a probability measure on $\R^m$ and is referred to as the \textit{control policy}. 
Then the KL control problem is given by
\begin{align*}
\min_{\pi} \underbrace{\Div{\,\rhopi(\cdot)\,}{\,\rhobar(\cdot)\,}\vphantom{\int}}_{\text{control cost}} + \underbrace{\int c(x') \, \rhopi(\ud x')}_{\text{state cost}},
\end{align*}
where $\rhobar(\cdot)$ is a reference (\textit{open loop}) measure on $\R^d$, and $c : \R^d \to [0,\infty)$, and $\mathrm{D}$ denotes KL divergence.
If $\rhobar$ is the law of $X_1$ when $U_0 \sim \pibar$, the optimal policy is given by
\begin{align}\label{eq:intro-pi-opt}
\pi\opt(\ud u) = \frac{1}{n}\, \pibar(\ud u)\, \exp(-c(f(x_0,u))), \qquad n := \int \exp(-c(f(x_0,u)))\, \pibar(\ud u).
\end{align}
In Sec.~\ref{sec:kl-control} we state and prove these results under technical assumptions on the model. Moreover, the results are extended to the $\dhor$-step KL control problem via dynamic programming.

This framework was originally introduced under the name \textit{path integral control} for systems in continuous time and continuous state space~\cite{kappen-2005}, and most of the literature in the past two decades has been in that setting
~\cite{theodorou-2012,kappen-2015,
kappen-2016,williams-2017}. The discrete-time formulations have only appeared recently~\cite{kashima-2022,patil-2024} and is important in practice because most modern control systems are implemented digitally.

The KL control problems have attracted attention in the robotics literature because of the following salient feature: the optimal control policy can be approximated using simulations of the open loop system. The steps are noted as follows:
\begin{enumerate}
    \item \textbf{Sample:} $\{W^i\}_{i=1}^{N} \iid \pibar$ \;
    \item \textbf{Simulate:} $X_1^i := f(x_0,W^i), \; 1 \le i \le N$, \;
    \item \textbf{Compute weights:} $\weight_i := \exp(-c(X_1^i)), \; 1 \le i \le N$, and finally
    \item \textbf{Approximate:} empirical approximation of the optimal policy~\eqref{eq:intro-pi-opt} is obtained as
    \begin{align*}
    \pi^{(N)}(\ud \con) := \frac{\sum_{i=1}^{N} \weight_i \, \delta_{W^i}(\ud \con)}{\sum_{j=1}^{N} \weight_j}.
    \end{align*}
\end{enumerate} 
The resulting algorithm is nown as 
Model Predictive Path Integral (MPPI) control algorithm~\cite{williams-2016}, which has been applied widely in robotics,
see~\cite{williams-2017,kazim-2024-survey,honda-2026-survey} for surveys.


A central question that motivates this work is the performance of MPPI algorithm in high dimensions. 
It has been noted in the literature that in higher dimensions the algorithm exhibits \emph{weight degeneracy}, wherein the weights concentrate on a few trajectories, with others being nearly zero~\cite[Sec.~I]{williams-2017},~\cite[Sec.~7.4]{kazim-2024-survey}.
Due to this, the number of samples required for accurate estimation increase rapidly with the state dimension -- in particular, exponentially fast for the linear quadratic control problem, as shown in Prop.~\ref{prop:enrts-bounds} of this paper. 

We introduce an alternative algorithm that uses an interacting particle system (IPS) to approximate the optimal policy~\eqref{eq:intro-pi-opt} as follows:
\begin{align*}
\pi^{(N)}(\ud \con) := \frac{1}{N}\sum_{i=1}^{N} \delta_{\widetilde{W}^i}(\ud \con), \;\; \text{ where } \;\; \widetilde{W}^i := W^i - L^{(N)}(h(X_1^i) + V_1^i), \;\; 1 \le i \le N,
\end{align*}
$h(x) := \sqrt{c(x)}$, $V_1^i \iid \normal(0,1)$, and the gain $L^{(N)}$ is computed using the empirical moments of the ensemble $\{W^i,X_1^i,V_1^i\}_{i=1}^{N}$ (the exact formula for $L^{(N)}$ is introduced in Sec.~\ref{sec:kl-alg}).
For the linear quadratic control problem, we show that the number of samples required by the IPS algorithm for accurate estimation grows only polynomially with the state dimension~$d$ (see Prop.~\ref{prop:enrts-bounds} for details). 

The proposed algorithm is inspired from the use of interacting particle systems in the state estimation literature, in particular, the Ensemble Kalman Filter (EnKF)~\cite{evensen-book} and Ensemble Rauch--Tung--Striebel Smoother (EnRTS)~\cite{raanes-2016}. 
Since each particle carries uniform weight, the issue of weight degeneracy is avoided~\cite{surace-2019,amir-cips}. 
These types of algorithms are known to be exact in the $N \to \infty$ limit for the linear Gaussian case~\cite{legland-2009,delmoral-2023,delmoral-2026-discrete}.
While such guarantees for nonlinear systems are not available, 
this class of algorithms have emerged as the workhorse methods for high-dimensional state estimation problems in the geosciences and weather prediction due to their superior empirical performance~\cite{evensen-book,katzfuss-2016,carrassi-2018,ott-2004}.

The link between control and estimation is given by duality~\cite{jkim-thesis}:
in~\eqref{eq:intro-pi-opt}, the $\pi\opt$ is interpreted as the posterior of a suitable Hidden Markov Model (HMM) with $\pibar$ playing the role of the prior distribution, and likelihood given by $e^{-c}$. 
The IPS algorithm is then obtained by approximating the posterior of the HMM with an EnRTS.

\subsection{Contributions}

\begin{enumerate}
\item \textbf{Discrete-time KL control 
(Sec.~\ref{sec:kl-control}).}
We formulate the finite-horizon KL control for systems $X_{k+1} = f(X_k,\Con_k)$ with $f$ only measurable, and characterize the value function and optimal policy by dynamic programming (see Prop.~\ref{prop:dp} for details).
This relaxes the assumptions of~\cite{kashima-2022}, in which authors assume $f(x,\cdot)$ is a diffeomorphism, that excludes for example, linear systems $f(x,u) = Ax + Bu$ in which $(A,B)$ is a controllable pair but $B$ is not necessarily invertible. A detailed comparison with~\cite{kashima-2022} is given in Rmk.~\ref{rmk:kashima}.

\item \textbf{Duality with smoothing (Sec.~\ref{sec:kl-duality}).}
We construct an HMM whose posterior smoothing distribution is the optimally controlled path measure, and express the value function and the optimal policy in terms of its likelihood and posterior respectively (see Prop.~\ref{prop:smoothing} for details).
To the best of our knowledge, this is the first time that the duality between KL control and smoothing has been established in discrete time, and for general measurable dynamics.

\item \textbf{IPS algorithm and error analysis (Sec.~\ref{sec:kl-alg}).}
We propose an interacting particle system (IPS) algorithm that approximates the optimal policy with an EnRTS.
For linear quadratic (LQ) problems, the mean squared error of the IPS control is shown to grow polynomially in $d$, whereas that of MPPI grows exponentially (see Prop.~\ref{prop:enrts-bounds} for details). 
These error bounds are verified numerically.
\end{enumerate}

This paper builds on our conference paper~\cite{anant-cdc-2025}, which treated one-step stochastic control in the setting of~\cite{kashima-2022}; here the formulation is extended to measurable dynamics and, through dynamic programming, to $\dhor$ time steps.

\subsection{Related literature}

\textbf{KL control and MPPI.}
Besides the continuous-time~\cite{kappen-2005,kappen-2015,kappen-2017} and discrete-time~\cite{patil-2024,kashima-2022} formulations discussed above, KL control extends to Markov decision processes as linearly solvable MDPs~\cite{todorov-2007}.
The importance sampling approach underlying MPPI is developed in~\cite{theodorou-2012,kappen-2016}.
Sample complexity bounds for MPPI-type algorithms appear in~\cite{patil-2024,yoon-2022}.

\textbf{Duality between control and estimation.}
The relation between optimal control and estimation is classical~\cite{jkim-thesis}.
Classically, it has been used to convert estimation problems into optimal control problems.
The opposite direction, converting optimal control problems into inference or sampling problems, has recently been used to design algorithms that avoid explicitly solving the Bellman (or Hamilton--Jacobi--Bellman) equation, which can be intractable
~\cite{
todorov-2008,
toussaint-2009,
kappen-2012,
rawlik-2013}
; see~\cite{levine-2018,honda-2026-survey} for reviews.
Our work follows this second direction.

\textbf{Interacting particle systems.}
Ensemble methods are the standard tools for high-dimensional state estimation in the geosciences
~\cite{carrassi-2018,
katzfuss-2016,
evensen-book}; see~\cite{delmoral-2021-1d} for further references.
In continuous time, the feedback particle filter~\cite{amir-2019-survey} is an interacting particle algorithm for general nonlinear filtering problems, of which the EnKF is the special case for linear Gaussian problems~\cite{amir-2019-survey}.
For linear Gaussian problems, the EnKF is known to converge at rate $1/\sqrt{N}$~\cite{legland-2009,delmoral-2021-1d,calvello-2026,delmoral-2026-discrete}, and the ensemble Kalman smoother to converge without a rate~\cite{mandel-2019}; we compare these results with ours after Prop.~\ref{prop:enrts-bounds}.
The analysis is harder in discrete time than in continuous time~\cite{delmoral-2021-1d}; see~\cite{delmoral-2023} for a review of the latter.

Interacting particle systems have also been used in control.
In model predictive control (MPC), similar to the moving horizon estimation (MHE) and MPC~\cite{rawlings-mayne} duality, interacting particle systems are used to obtain the optimal control as the maximum a posteriori estimate of a smoothing problem~\cite{deshpande-2024,bakolas-2026,kurosawa-2025}.
In continuous time, the HJB equation can be transformed into the Zakai equation of nonlinear filtering~\cite{fleming-1982}, whose solution is then sampled with an EnKF-based interacting particle system~\cite{anant-2022,anant-cdc-2024,anant-l4dc}.
A related approach uses the Mitter--Newton duality~\cite[App.~A]{jkim-thesis} to transform the HJB equation into the equations of smoothing~\cite{reich-2024,maoutsa-2022}.

\subsection{Organization}

Sec.~\ref{sec:kl-control} formulates the KL control problem, first for one time step and then for $\dhor$ steps.
Sec.~\ref{sec:kl-duality} establishes the duality with Bayesian smoothing, and Sec.~\ref{sec:kl-lq} specializes both to the LQ case.
Sec.~\ref{sec:kl-alg} presents MPPI and the IPS algorithm, their error analysis, and a comparison with related approaches, and Sec.~\ref{sec:kl-num-results} contains numerical examples.

\subsection*{Notation}

For an integer $T \ge 0$, $\intbox{T} := \{0,1,\ldots,T\}$, and $s_{n_1:n_2} := (s_{n_1}, s_{n_1+1}, \ldots, s_{n_2})$.
For a Euclidean space $\Scal$, let $\B(\Scal)$ be the Borel $\sigma$-algebra. For the measurable space $\Sbb := (\Scal,\B(\Scal))$, we let $\Pcal(\Sbb)$ be the set of probability measures on $\Sbb$.
For $\mu \in \Pcal(\Sbb)$ and a measurable $r : \Scal \to \R$, $\mu(r) := \int r(x)\, \mu(\ud x)$.
Let $\nu,\mu \in \Pcal(\Sbb)$. Then $\nu$ is \textit{absolutely continuous} with respect to $\mu$  if 
\begin{align*}
\mu(\mathsf{A}) = 0 \;\;\text{implies}\;\; \nu(\mathsf{A}) = 0 \forall \mathsf{A} \in \B(\Scal),
\end{align*}
and denoted by $\nu \ll \mu$. For $\nu \ll \mu$, we denote the Radon-Nikodym derivative by $\frac{\ud \nu}{\ud \mu}$ \cite[Ch. 10]{resnick}. The relative entropy (KL divergence) between $\nu$ and $\mu$ is defined as:
\begin{align*}
\Div{\nu}{\mu} := \nu\Big(\log \frac{\ud \nu}{\ud \mu}\Big) \;\; \text{if } \nu \ll \mu, \qquad \text{and} \qquad \Div{\nu}{\mu} := +\infty \;\; \text{otherwise},
\end{align*}
with the convention $0 \log 0 = 0$~\cite[Ch.~1.4]{dupuis}.

Let $(\Omega,\Fcal,\Pbb)$ be a probability space.
For a random variable $X$, $\cov{X}$ denotes its covariance.
Let $\normal(\mu,\Sigma)$ denote the Gaussian measure with mean $\mu \in \R^d$ and covariance $\Sigma \in \R^{d \times d}_{++}$. 

\begin{definition}[{\cite[Defn. 3.2.2]{tong}}]
A random variable $X$ with mean $\mu \in \R^d$ and covariance $\Sigma \in \R^{d \times d}_{+}$ is said to have a \textit{singular} (alternatively, \textit{degenerate}) \textit{normal distribution} if $\det(\Sigma) = 0$ and for some $r < d$ there exists $\tilde{B} \in \R^{d \times r}$ 
such that 
$X \stackrel{\mathrm{dist}}{=} \tilde{B}\tilde{X}_r + \mu$, 
where $\tilde{X}_r \sim \normal(0,\id_r)$. 
\end{definition}
Let $\normal^{\degn}(\mu,\Sigma)$ denote the measure of a singular normal distribution with mean $\mu$ and covariance $\Sigma$.


\begin{definition}[{\cite[Ch.~8]{kallenberg}}]
Let $\Xcal$, $\Ucal$ and $\Zcal$ be Euclidean spaces, and $\Xbb := (\Xcal,\B(\Xcal))$.
\begin{enumerate}
    \item A map $\pi : \Xcal \times \B(\Ucal) \to [0,1]$ is a \emph{Markov kernel} if for each $x \in \Xcal$, the map $\pi(\cdot \mid x)$ is a probability measure on $(\Ucal, \B(\Ucal))$, and for each $\Bsf \in \B(\Ucal)$, the map $\pi(\Bsf \mid x)$ is $\B(\Xcal)$-measurable.
    \item A map $\Gamma : \Zcal \times \B(\Xcal) \to [0,1]$ is the \emph{conditional probability measure} of $X$ given $Z$ if it is a Markov kernel and 
\end{enumerate}
\begin{align*}
        \int \ind{\Bsf}(\omega) \,\Gamma(\mathsf{A} \mid Z(\omega)) \,\Pbb(\ud \omega) 
        = \int \ind{\Bsf}(\omega)\, \E{\ind{X \in \mathsf{A}} \mid \Fcal_Z}(\omega)\, \Pbb(\ud \omega), \quad \Bsf \in \Fcal_Z,\,\,\mathsf{A}\in\B(\Xcal).
\end{align*}
\end{definition}


\section{KL control problem}
\label{sec:kl-control}

In this paper we consider two measurable spaces:
\begin{enumerate}
\item state space: $\Xbb = (\Xcal,\B(\Xcal))$ where $\Xcal = \R^d$,
\item control space: $\Ubb = (\Ucal,\B(\Ucal))$ where $\Ucal= \R^m$.
\end{enumerate}

\subsection{Control system}
\label{sec:kl-dynamical-system-one-step-prelim}

\begin{assumption}\label{assn:dyn-sys-one-step-prelim}
$f : \Xcal \times \Ucal \to \Xcal$ is measurable.
\end{assumption}

Consider the discrete-time dynamics given by
\begin{align}
\label{eq:dyn-sys-one-step-prelim}
X^+ = f(X,\Con).
\end{align}

A \textit{control policy} is defined to be a Markov kernel $\pi : \Xcal \times \Pcal(\Ubb) \to [0,1]$, and denoted as $\pi(\cdot \mid x)$ for $x \in \Xcal$.
The corresponding \textit{state transition kernel} $\rho^{\pi} : \Xcal \times \Pcal(\Xbb) \to [0,1]$ gives the conditional probability measure of $X^+$ when $X = x$ and $\Con \sim \pi (\cdot \mid x)$.
We fix a control policy $\pibar : \Xcal \to \Pcal(\Ubb)$, which satisfies
\begin{align*}
    \pibar(\cdot \mid x) = \pibar(\cdot \mid x') \forall x,x' \in \Xcal.
\end{align*}
Such a policy is referred to as an \textit{open loop policy} and the associated state transition kernel is referred to as the \textit{open loop transition kernel} $\rhobar : \Xcal \to \Pcal(\Xbb)$. Since the open loop policy is independent of the state, we denote it as $\pibar(\cdot)$.
A control policy $\pi$ is said to be \textit{admissible} if $\pi(\cdot \mid x) \ll \pibar(\cdot) \forall x \in \Xcal$. The set of admissible policies is denoted by $\Pi$. 

\begin{proposition}\label{prop:kernel-one-step-prelim}
Consider~\eqref{eq:dyn-sys-one-step-prelim} under Assn.~\ref{assn:dyn-sys-one-step-prelim} hold, and let $\pi$ be a control policy. Then:
\begin{enumerate}
\item The state transition kernel $\rho^{\pi} : \Xcal \times \Pcal(\Xbb) \to [0,1]$ is a Markov kernel.
\item The state transition kernel $\rho^{\pi} : \Xcal \to \Pcal(\Xbb)$ satisfies the following relation:
        \begin{align}\label{eq:kernel-one-step-prelim}
        \rho^{\pi}(\mathsf{A} \mid x) =
        \int \ind{f(x,\con) \in \mathsf{A}} \pi(\ud \con \mid x), \quad x\in \Xcal, \,\, \mathsf{A} \in \B(\Xcal).
        \end{align}
\item if $\pi \in \Pi$, then $\rho^{\pi}(\cdot \mid x) \ll \rhobar(\cdot \mid x)$ for all $x \in \Xcal$.
\end{enumerate}
\end{proposition}
\begin{proof}
Fix $x \in \Xcal$ and let $F := f(x,\cdot)$.
Then (i) follows from~\cite[Cor.~7.26.1]{bertsekas-shreve}. 
and~\eqref{eq:kernel-one-step-prelim} follows from transformation theorem~\cite[Thm 5.5.1]{resnick}. 
Now let $\mathsf{A} \in \B(\Xcal)$. 
Since $\pi \ll \pibar$, $\pibar(F\inv(\mathsf{A})) = 0$ implies $\pi(F\inv(\mathsf{A})) = 0$. Using~\eqref{eq:kernel-one-step-prelim}, (iii) follows.
\end{proof}

Now let $\dhor \ge 1$ is a natural number and consider the finite time horizon given by the set $\intbox{\dhor} := \{0,1,\ldots,T\}$. 
The control system is defined as follows:
\begin{subequations}\label{eq:MP}
\begin{align}
X_{k+1} &= f(X_k,\Con_k), \quad \Con_k \sim \pi_k(\cdot \mid X_k), \quad k \in \intbox{\dhormo},\\ 
X_0 &= x_0,
\end{align}    
\end{subequations}
where at each time $k$, the control policy $\pi_k$ induces a transition kernel $\rhopi[k]$ given by Prop.~\ref{prop:kernel-one-step-prelim}.
The associated \textit{open loop dynamics} are defined as
\begin{subequations}\label{eq:noise-dynamics}
\begin{align}
\bar{X}_{k+1} &= f(\bar{X}_k,\Wn_k), \quad k \in \intbox{\dhormo}, \\ 
\bar{X}_0 &= x_0,
\end{align}    
\end{subequations}
where $\Wn_{0:\dhormo}$ are i.i.d.\ with $\Wn_0 \sim \pibar$, and we recall the associated \textit{open loop transition kernel} denoted by $\rhobar[k](\cdot \mid x)$.

\subsection{Optimal control problem}
\label{sec:kl-ocp}

\begin{assumption}\label{assn:kl-cost}
The state costs $c_k : \Xcal \to [0,\infty)$ are measurable for each $k \in \intbox{\dhor}$.
\end{assumption}

We first consider one time step ($\dhor = 1$) since the $\dhor$-step case reduces to it by dynamic programming.
For $\pi \in \Pi$ and $x_0 \in \Xcal$, the KL control cost for~\eqref{eq:dyn-sys-one-step-prelim} is defined as
\begin{align}\label{eq:KL-cost-one-step-prelim}
\KL(\pi; c_1, x_0) := \Div{\,\rhopi( \cdot \mid x_0)\,}{\,\rhobar( \cdot \mid x_0)\,} + \int c_1(x') \, \rhopi(\ud x' \mid x_0).
\end{align}
and the one-step KL control problem is given by
\begin{subequations}\label{eq:one-step-KL-prelim}
\begin{alignat}{3}
  & v_0(x_0) := && \min_{\pi \in \Pi} \quad
       c_0(x_0) \;+\;\KL(\pi; c_1, x_0)
  && \rlap{\hspace{2em}\raisebox{-2.35ex}[0pt][0pt]{(KL Control)}} \\
  & \text{s.t.}
      && X_1 = f(x_0, \Con_0) \quad \text{and} \quad \Con_0 \sim \pi(\cdot \mid x_0).
\end{alignat}
\end{subequations}
The $v_0$ is referred to as \textit{value function}.

\begin{proposition}\label{prop:dp-one-step-prelim}
Let Assn.~\ref{assn:dyn-sys-one-step-prelim} and Assn.~\ref{assn:kl-cost} hold.
Then the optimal policy of~\eqref{eq:one-step-KL-prelim} is
\begin{align}
\pi\opt(\ud \con \mid x_0) &= \frac{1}{\npi_0}\, \pibar(\ud \con)\, \exp(-c_1(f(x_0,\con))), \quad x_0 \in \Xcal, \label{eq:pi-opt-one-step-prelim} 
\end{align}
where the normalization constant is given by $\npi_0 := \int\exp(-c_1(f(x_0,\con))) \pibar(\ud \con).$
Moreover, the value function satisfies $v_0(x_0) = c_0(x_0) - \log \npi_0$. 
\end{proposition}
\begin{proof}
\App\ref{sec:app:proof-dp-onestep}.
\end{proof}

For $\dhor > 1$, a sequence of admissible policies $\pi_{0:\dhormo} \in \Pi^{\dhor}$ is chosen, and the $\dhor$-step KL control problem is
\begin{subequations}\label{eq:KL}
\begin{align}
& \min_{\pi_{0:\dhormo} \in \Pi^{\dhor}}
\E{\sum_{k=0}^{\dhormo} \Big( c_k(X_k) + \Div{\rhopi[k](\cdot \mid X_k)}{\rhobar(\cdot \mid X_k)} \Big) \;+\; c_{\dhor}(X_{\dhor})} \label{eq:KL1} \\
& \;\; \text{s.t.} \quad X_{k+1} = f(X_k,\Con_k), \;\;\; \Con_k \sim \pi_k(\cdot \mid X_k), \;\; k \in \intbox{\dhormo}, \;\; \text{and} \;\; X_0 = x_0. \label{eq:KL2}
\end{align}
\end{subequations}

For every $k \in \intbox{\dhor}$ the value function of~\eqref{eq:KL} is defined  as:
\begin{subequations}\label{eq:vf-defn}
\begin{align}
&v_k(x):= \min_{\pi_{k:\dhormo} \subset \Pi_{k:\dhormo}} 
\E{  \sum_{l=k}^{\dhormo}  \Q_l(X_l)  + \Div{\rhopi[k](\cdot \mid X_l)}{\rhobar[l](\cdot \mid X_l)} + \Q_{\dhor}(X_{\dhor})}\\
&\text{s.t.} \quad X_{l+1} = f(X_l,\Con_l), \;\;\; \Con_l \sim \pi_l(\cdot \mid X_l), \quad k \le l \le \dhormo, \;\; \text{and} \;\; X_k = x.
\end{align}
\end{subequations}

The connection to the one-step control problem is given by dynamic programming. It relies on observing that the cost in~\eqref{eq:KL1} takes the form $c_0(x) + \E{\sum_{l=0}^{\dhormo} \KL(\pi_l; c_{l+1}, X_l)}$.  

\begin{proposition}[Dynamic programming]\label{prop:dp}
Consider the KL control problem~\eqref{eq:KL} under Assn.~\ref{assn:dyn-sys-one-step-prelim} and Assn.~\ref{assn:kl-cost}.
The value function~\eqref{eq:vf-defn} satisfies the backward recursion given by 
\begin{subequations}\label{eq:dp-v}
\begin{align}
&v_k(x) = \Q_k(x) \; + \; \min_{\pi_k \in \Pi} \KL(\pi_k; v_{k+1}, x) , \quad x \in \Xcal, \;\; k \in \intbox{\dhormo}, \\[3pt]
&v_{\dhor}(x) = \Q_{\dhor}(x), \quad x \in \Xcal.
\end{align}
\end{subequations}
The optimal control policy is given by
\begin{subequations}\label{eq:pi-opt}
\begin{align}
\pi\opt_k(\ud \con \mid x) &= \frac{1}{\npi_k}\pibar(\ud\con) \exp(-v_{k+1}(f(x,\con)), \;\; u \in \Ucal, \;\; x \in \Xcal, \;\; k \in \intbox{\dhormo}\\[3pt]
\npi_k(x) &:= \pibar(\exp\left( -v_{k+1}(f(x,\cdot))\right)), \;\; x \in \Xcal \;\; k \in \intbox{\dhormo}.
\end{align}
\end{subequations}
Finally under~\eqref{eq:pi-opt}, \eqref{eq:dp-v} 
\begin{align}\label{eq:vf-openloop}
v_k(x) = -\log \E{\exp\Big(-\sum_{l=k}^{\dhor} \Q_l(\bar{X}_l)\Big) \bigm\vert \bar{X}_k = x}, \quad x \in \Xcal, \;\; k \in \intbox{\dhor},
\end{align}
where $\bar{X}_{k:\dhor}$ follows the open loop dynamics~\eqref{eq:noise-dynamics}.
\end{proposition}
\begin{proof}
\App\ref{sec:app:prop-dp}.
\end{proof}
The~\eqref{eq:vf-openloop} is known as the \textit{path integral representation} of the value function
~\cite{kappen-2005,kashima-2022}.

\begin{remark}[Comparison with~\cite{kashima-2022}]\label{rmk:kashima}
Prop.~\ref{prop:dp} extends~\cite[Thm.~4.1]{kashima-2022} in two ways.

\textbf{(i) Dynamics:}~\cite{kashima-2022} assumes that $f(x,\cdot)$ is a $C^1$ diffeomorphism and that $\pibar$, $\pi_k(\cdot \mid x)$ and the law of $X_0$ have densities~\cite[Sec.~2, Assn.~3.2]{kashima-2022}, so that $\rhopi[k](\cdot \mid x)$ has a density.
This excludes, for example, $f(x,u) = Ax + Bu$ with $(A,B)$ controllable and $\mathrm{rank}(B) < d$, for which $\rhopi[k](\cdot \mid x)$ is a degenerate Gaussian measure (Sec.~\ref{sec:kl-lq}). Viewing the transition kernels as measures removes the need for densities.

\textbf{(ii) Cost:}~\cite{kashima-2022} requires the expected open-loop cost $\E{\sum_{k=0}^{\dhor} c_k(\bar{X}_k)}$ to be finite~\cite[Assn.~3.2]{kashima-2022}, whereas we only require the costs to be bounded below, a standard assumption in stochastic control~\cite[Ch.~1]{bertsekas-shreve}.
For example, with $\dhor = 1$, $d = m = 1$, $f(x,u) = x + u$, $c_k(x) = |x|$ and $\pibar$ a Cauchy distribution, the expected open-loop cost is infinite, but Prop.~\ref{prop:dp} still holds.
\end{remark}

\section{Duality with Bayesian smoothing}
\label{sec:kl-duality}

In this section we construct a hidden Markov model (HMM) whose posterior distribution gives the optimal policy of the KL control problem~\eqref{eq:KL}.

\subsection{Hidden Markov Model (HMM)}
Let $\Zcal = \R^p$, and $\Zbb := (\Zcal,\B(\Zcal))$. 
\begin{assumption}\label{assn:msm-smoothing}
Let $h_k : \Xcal \to \Zcal$ be measurable functions for each $k \in \intbox{\dhor}$.
\end{assumption}

Consider a pair of stochastic processes $(Y,Z)$ defined as follows. The \textit{state process} $\{ Y_k \}_{k=0}^{T}$ is $\Xcal-$valued and follows the one-step transition given by
\begin{subequations}\label{eq:hmm}
\begin{align}
Y_{k+1} &= f(Y_k,W_k), \quad W_k \sim \Gamma_{W_k}, \quad k \in \intbox{\dhormo}, \\
Y_0 &\sim \Gamma_{Y_0},
\end{align}
where 
$\Gamma_{W_k} \in \Pcal(\Ubb)$ for $k \in \intbox{\dhormo}$, and $\Gamma_{Y_0} \in \Pcal(\Xbb)$. 
The \textit{observation process} $\{Z_k\}_{k=0}^{T}$ is $\Zcal-$valued, and is given by the following model: 
\begin{align}\label{eq:hmm-obs}
Z_k &= h_k(Y_k) + V_k, 
\quad V_k \sim \normal(0,\V_k\inv), 
\quad k \in \intbox{\dhor}.
\end{align}
\end{subequations}
Let the realizations of the observation process $\{Z_k\}_{k=0}^{T}$ be denoted by $\{\msmrlz_k\}_{k=0}^{T} \subset \Zcal^{\dhorpo}$, and suppose that the random variables 
$Y_0$,
$\{W_k\}_{k \in \intbox{\dhormo}}$,
$\{V_k\}_{k \in \intbox{\dhor}}$
are independent.

The HMM~\eqref{eq:hmm} has the same state space $\Xcal$ and dynamics $f$ as the control system~\eqref{eq:MP}, and the process noise $W_k$ in~\eqref{eq:hmm} takes the place of the control $\Con_k$ in~\eqref{eq:MP}, and the observations $Z_k$ in~\eqref{eq:hmm} are the only new ingredient.
See Tb.~\ref{tb:model-one-step-prelim} for a summary.

\textbf{Notation:}
We use $\Gamma$ for probability measures associated with~\eqref{eq:hmm}, e.g., $\Gamma_{Y_1}$ (resp. $\Gamma_{Y_{1} \mid Z_{0:\dhor}}$) denote the measure of $Y_1$ (resp. the conditional measure of $Y_{1}$ given $Z_{0:\dhor}$), and $\gamma_{Y_1}$ (resp. $\gamma_{Y_{1} \mid Z_{0:\dhor}}$) denote the density whenever it exist.



\begingroup
\renewcommand{\arraystretch}{1.5}
\begin{table}
\centering
\caption{Relation between KL control model in Sec.~\ref{sec:kl-dynamical-system-one-step-prelim} and HMM model in Sec.~\ref{sec:kl-duality} }
\label{tb:model-one-step-prelim}
\begin{tabular}{cccc} \toprule
&&  KL control~\eqref{eq:KL} & HMM~\eqref{eq:hmm} \\
\midrule
State space & $\Xcal$ & $X_k$ & $Y_k$ \\
Control space & $\Ucal$ & $U_k$ & $W_k$ \\
Observation space & $\Zcal$ & -- & $Z_k$ \\
\bottomrule
\end{tabular}
\end{table}
\endgroup

For HMM~\eqref{eq:hmm}, consider the optimization problem given by
\begin{align}\label{eq:bayesian-smoothing-one-step-prelim}
\hspace*{-3.5em}
    \min_{\Gamma \in \Pcal((\X)^{\dhorpo})} \;\; \Div{\Gamma}{\Gamma_{Y_{0:\dhor}}} + \int \left( \sum_{k=0}^{\dhor} \half |\msmrlz_k - h_k(y_k)|^2_{\V_k} \right) \, \Gamma(\ud y_{0:\dhor})
    \smash{\rlap{\hspace{1em}$\biggl(\,\vcenter{\baselineskip=1.2em \hbox{ \,Bayesian}\hbox{Smoothing}}\,\biggr)$}} 
\end{align}
This is the problem of Bayesian smoothing, and the discrete-time equivalent of~\cite{jinkim-2020-md}. 
Under Assn.~\ref{assn:dyn-sys-one-step-prelim} and Assn.~\ref{assn:msm-smoothing},
its solution is the posterior smoothing measure and is given by the Bayes' formula (see \App\ref{sec:app:gibbs} for details):
\begin{align}\label{eq:bayesian-smoothing-opt-measure}
\Gamma_{Y_{0:\dhor} \mid Z_{0:\dhor}}(\ud y_{0:\dhor} \mid \msmrlz_{0:\dhor})
&= \frac{1}{\ngamma} \exp\left(-\sum_{k=0}^{\dhor} \half |\msmrlz_k - h_k(y_k)|^2_{\V_k}\right) \Gamma_{Y_{0:\dhor}}(\ud y_{0:\dhor})
\end{align}
where $\ngamma$ is the normalization constant defined as
\begin{align*}
\ngamma &:= \int \exp\left(-\sum_{k=0}^{\dhor} \half |\msmrlz_k - h_k(y_k)|^2_{\V_k}\right) \Gamma_{Y_{0:\dhor}}(\ud y_{0:\dhor}).
\end{align*}

\subsection{Main result}

\begin{definition}
The KL control problem~\eqref{eq:KL} and the HMM~\eqref{eq:hmm} are \emph{compatible} if
\begin{subequations}\label{eq:compatibility}
\begin{align}
c_k(x) &= \half |\msmrlz_k - h_k(x)|^2_{\V_k}, \quad x \in \Xcal, \;\; k \in \intbox{\dhor}, \\[3pt]
\Gamma_{W_k}(\Bsf) &= \pibar(\Bsf), \quad \Bsf \in \B(\Ucal), \;\; k \in \intbox{\dhormo}.
\end{align}
\end{subequations}
\end{definition}

\begin{remark}[Choice of observation model]\label{rmk:choice}
The selection of $p$, $h_k$, $\V_k$ and $\msmrlz_k$ to satisfy~\eqref{eq:compatibility} is a design choice.
One valid way is $p = 1$, $h_k = (2c_k)^{1/2}$, $\V_k = 1$ and $\msmrlz_k = 0$ for $k \in \intbox{\dhor}$.
For quadratic control costs, Sec.~\ref{sec:kl-lq} prescribes a different (and more natural) choice  of parameters.
\end{remark}

\subsubsection{One-step case}
\label{sec:kl-duality-one-step}

Let $\dhor = 1$.
Since $W_0$ is independent of $(Y_0,V_0)$, and $Z_1 = h_1(f(Y_0,W_0))$, Bayes' formula gives the conditional measure of $W_0$ given $(Y_0,Z_{0:1})$ as
\begin{subequations}\label{eq:cond-W-one-step-prelim}
\begin{align}
\underbrace{\Gamma_{W_0 \mid Y_0, Z_{0:1}}(\ud w \mid y_0, \msmrlz_{0:1})}_{\text{posterior}}
&= \frac{1}{\nw_0}\, \underbrace{\Gamma_{W_0}(\ud w)}_{\text{prior}} \; \underbrace{\exp\Big(-\half \big|\msmrlz_1 - h_1(f(y_0,w))\big|^2_{\V_1}\Big)}_{\text{likelihood}}, \\[3pt]
\nw_0 &:= \int \exp\Big(-\half \big|\msmrlz_1 - h_1(f(y_0,w'))\big|^2_{\V_1}\Big)\, \Gamma_{W_0}(\ud w').
\end{align}
\end{subequations}
This has a structure similar to the optimal policy~\eqref{eq:pi-opt-one-step-prelim}, and under~\eqref{eq:compatibility} the two are equal:
\begin{align*}
\pi\opt(\Bsf \mid x_0) = \Gamma_{W_0 \mid Y_0, Z_{0:1}}(\Bsf \mid x_0, \msmrlz_{0:1}), \quad \Bsf \in \B(\Ucal), \;\; x_0 \in \Xcal.
\end{align*}

Moreover, by~\eqref{eq:compatibility}, the value function~\eqref{eq:vf-defn} is related to the negative log-likelihood:
\begin{align*}
-\log \gamma_{Z_{0:1} \mid Y_0}(\msmrlz_{0:1} \mid x_0) &= -\log \Big[\gamma_{Z_0 \mid Y_0}(\msmrlz_0 \mid x_0) \int \gamma_{Z_1 \mid Y_1}\big(\msmrlz_1 \mid f(x_0,w)\big)\, \Gamma_{W_0}(\ud w)\Big] \\
&= c_0(x_0) - \log \npi_0 + (\mathrm{const.}) = v_0(x_0) + (\mathrm{const.}) 
\end{align*}

Finally suppose that $\Gamma_{Y_0} = \delta_{x_0}$, the Dirac measure at $x_0 \in \Xcal$.
Then a direct comparison between the structure of the KL control problem~\eqref{eq:one-step-KL-prelim} and the Bayesian smoothing problem~\eqref{eq:bayesian-smoothing-one-step-prelim} shows that upon selecting $\Con_0 \sim \pi\opt(\cdot \mid x_0)$ in~\eqref{eq:one-step-KL-prelim}, the law of $X_{0:1}$ coincides with the posterior smoothing measure $\Gamma_{Y_{0:1} \mid Z_{0:1}}(\cdot \mid \msmrlz_{0:1})$ in~\eqref{eq:bayesian-smoothing-opt-measure}.

\subsubsection{$\dhor$-step case}
\label{sec:kl-duality-T-step}
For $\dhor > 1$, the formula analogous to~\eqref{eq:cond-W-one-step-prelim} is given by
\begin{align}\label{eq:hmm-bayes-kernel}
\Gamma_{W_k \mid Y_k, Z_{0:\dhor}}(\ud w \mid y, \msmrlz_{0:\dhor})
\;\propto\;
\Gamma_{W_k}(\ud w)\; \gamma_{Z_{k+1:\dhor} \mid Y_{k+1}}\big(\msmrlz_{k+1:\dhor} \mid f(y,w)\big),
\quad k \in \intbox{\dhormo}.
\end{align}

The following result states the duality between the KL control problem~\eqref{eq:KL} and the Bayesian smoothing problem~\eqref{eq:bayesian-smoothing-one-step-prelim}.

\begin{proposition}[KL control -- Bayesian smoothing duality]
\label{prop:smoothing}
Suppose that Assn.~\ref{assn:dyn-sys-one-step-prelim}, Assn.~\ref{assn:kl-cost}, Assn.~\ref{assn:msm-smoothing} and the compatibility condition~\eqref{eq:compatibility} hold for the KL control problem~\eqref{eq:KL} and the HMM~\eqref{eq:hmm}. Then:
\begin{enumerate}
\item \textbf{(Value function)} For every $k \in \intbox{\dhor}$, there exists $\nval_k \in (0,\infty)$ such that the value function of~\eqref{eq:KL} is related to the likelihood of the HMM~\eqref{eq:hmm} by
\begin{align}\label{eq:duality-vf}
v_k(x) = \log \nval_k - \log \gamma_{Z_{k:\dhor} \mid Y_k}(\msmrlz_{k:\dhor} \mid x), \quad x \in \Xcal.
\end{align}
\item \textbf{(Optimal policy)} For every $k \in \intbox{\dhormo}$, the optimal policy of~\eqref{eq:KL} is given by the posterior distribution~\eqref{eq:hmm-bayes-kernel} of~\eqref{eq:hmm}:
\begin{align}\label{eq:duality-opt-con}
\pi_k\opt(\Bsf \mid x) = \Gamma_{W_k \mid Y_k, Z_{0:\dhor}}(\Bsf \mid x, \msmrlz_{0:\dhor}), \quad \Bsf \in \B(\Ucal), \;\; \Gamma_{Y_k}\text{-a.e. } x \in \Xcal.
\end{align}
\item \textbf{(Path measure)} If $\Gamma_{Y_0} = \delta_{x_0}$ and $U_k\sim \pi_k\opt(\cdot \mid X_k)$ for each $k \in \intbox{\dhor}$ in~\eqref{eq:MP}, then the law of $X_{0:\dhor}$ in~\eqref{eq:MP}, coincides with the posterior measure $\Gamma_{Y_{0:\dhor} \mid Z_{0:\dhor}}(\cdot \mid \msmrlz_{0:\dhor})$.
\end{enumerate}
\end{proposition}
\begin{proof}
\App~\ref{sec:app:proof-smoothing}.
\end{proof}

\begin{corollary}\label{cor:open-loop}
If $\Gamma_{Y_0} = \delta_{x_0}$ in~\eqref{eq:hmm}, then $\pi_0\opt(\Bsf \mid x_0) = \Gamma_{W_0 \mid Z_{0:\dhor}}(\Bsf \mid \msmrlz_{0:\dhor}), \;\; \Bsf \in \B(\Ucal).$
\end{corollary}
\begin{proof}
    Follows by applying the tower property of conditional expectation to~\eqref{eq:duality-opt-con}.
\end{proof}
Consequently, any numerical smoother for the HMM~\eqref{eq:hmm} (see for example,~\cite{reich-book,sarkka}) yields an approximation of the optimal policy.
The connection is summarized in Tb.~\ref{tb:duality}.

\begingroup
\renewcommand{\arraystretch}{1.5}
\begin{table}
\centering
\caption{Relation between KL control~\eqref{eq:KL} and HMM~\eqref{eq:hmm} as shown in Prop.~\ref{prop:smoothing}.}
\label{tb:duality}
\begin{tabular}{llll} \toprule
\multicolumn{2}{c}{KL control~\eqref{eq:one-step-KL-prelim}} & \multicolumn{2}{c}{HMM~\eqref{eq:hmm}} \\ 
\cmidrule(lr){1-2}\cmidrule(lr){3-4}
Open loop policy & $\pibar$ & $\Gamma_{W_k}$ & Process noise \\[5pt]
{State cost} & $c_k(x)$ & $\half |\msmrlz_k - h_k(x)|^2_{\V_k\inv}$ & {Measurement} \\[5pt] 
Value function & $v_k(x)$ & $-\log \Gamma_{Z_{k+1:T}|Y_k}(\msmrlz_{k+1 : T} \mid x)$ & Likelihood \\[5pt]
Optimal policy & $\pi_k\opt(\cdot \mid x)$ & $\Gamma_{W_k|Y_k,Z_{0:T}}(\cdot \mid x, \msmrlz_{0:T})$ & Conditional measure \\
\bottomrule
\end{tabular}
\end{table}
\endgroup

\section{Example: Linear quadratic (LQ) control}
\label{sec:kl-lq}

In this section we specialize the results in Sec.~\ref{sec:kl-control} and Sec.~\ref{sec:kl-duality} to the case of linear dynamics, Gaussian noise and quadratic costs.
\begin{assumption}\label{assn:lq}
\begin{enumerate}
\item $\Xcal = \R^d$ and $\Ucal = \R^m$.
\item $f(x,u) = Ax + Bu$, where $A \in \R^{d \times d}$ and $B \in \R^{d \times m}$.
\item $c_k(x) = \half x\tp Q_k x$, where $Q_k \in \R^{d \times d}_{+}$, for $k \in \intbox{\dhor}$.
\item $\pibar = \normal(0,R\inv)$, where $R \in \R^{m \times m}_{++}$.
\end{enumerate}
\end{assumption}
Consider a linear Gaussian policy $\pi_k(\cdot \mid x) = \normal(K_k x, \Sigma)$ with $\Sigma \in \R^{m \times m}_{++}$.
It is admissible, since two Gaussian measures on $\R^m$ with invertible covariances are mutually absolutely continuous~\cite[Thm.~3.7]{bogachev-1996}.
Given $X_k = x$, the next state $X_{k+1}$ is Gaussian with mean $(A + BK_k)x$ and covariance $B\Sigma B\tp$. 
If $\mathrm{rank}(B) < d$, then $B\Sigma B\tp$ is singular, 
and $\rhopi[k](\cdot \mid x)$ and $\rhobar(\cdot \mid x)$ are degenerate Gaussian measures supported on the affine subspace $\{Ax + Bu : u \in \Ucal\}$~\cite[pg.~522, Note~1]{rao}, and do not admit density on $\Xcal$.
They are nonetheless given by Prop.~\ref{prop:kernel-one-step-prelim}(i): 
\begin{align*}
    \rhopi[k](\Asf \mid x) = \pi_k\left(\{\con \in \Ucal : Ax + B\con \in \Asf\} \mid x\right), \quad \Asf \in \B(\Xcal), \;\; x \in \Xcal.
\end{align*}
Hence the results of Sec.~\ref{sec:kl-control} apply.
This is an example of the case excluded by~\cite{kashima-2022} (Rmk.~\ref{rmk:kashima}).

The following result is a special case of Prop.~\ref{prop:dp} under Assn.~\ref{assn:lq}.
\begin{proposition}\label{prop:kl-lq}
Consider the KL control problem~\eqref{eq:KL} under Assn.~\ref{assn:lq}.
Then $v_k(x) = \half x\tp P_k x + \nval_k$ for $x \in \Xcal$ and $k \in \intbox{\dhor}$, where $\{P_k\}_{k \in \intbox{\dhor}} \subset \R^{d \times d}_{+}$ solves the Riccati difference equation
\begin{subequations}\label{eq:rde}
\begin{align}
P_k &= A\tp P_{k+1} A + Q_k - A\tp P_{k+1} B(B\tp P_{k+1}B + R)\inv B\tp P_{k+1} A, \quad k \in \intbox{\dhormo}, \\
P_{\dhor} &= Q_{\dhor},
\end{align}
\end{subequations}
and $\nval_k := \sum_{l=k+1}^{\dhor} \half \log\det(\id_m + R\inv B\tp P_l B)$.
The optimal policy is given by
\begin{subequations}\label{eq:pi-opt-lq}
\begin{align}
\pi_k\opt(\cdot \mid x) &= \normal\big(K_k\opt x, (R + B\tp P_{k+1} B)\inv\big), \quad x \in \Xcal, \;\; k \in \intbox{\dhormo}, \nonumber \\
K_k\opt &:= -(B\tp P_{k+1}B + R)\inv B\tp P_{k+1} A, \qquad k \in \intbox{\dhormo}. \label{eq:Kk-opt}
\end{align}    
\end{subequations}
\end{proposition}
\begin{proof}
\App\ref{sec:app:kl-lq}.
\end{proof}

The gain $K_k\opt$ and the Riccati equation~\eqref{eq:rde} are same as the classical LQR problem with costs $Q_k$ and $R$~\cite{astrom}. 
%
To specialize Prop.~\ref{prop:smoothing}, we choose the model in~\eqref{eq:hmm-obs} as follows.
\begin{assumption}\label{assn:lq2}
\begin{enumerate}
\item $p = d$, $h_k(x) := Q_k^{\half} x$, $\V_k = \id_d$ and $\msmrlz_k = 0$ for $k \in \intbox{\dhor}$, and $\Gamma_{W_k} = \pibar$ for $k \in \intbox{\dhormo}$.
\item $Y_0$ is Gaussian with mean $\mu_0$ and covariance $\Sigma_0 \in \R^{d \times d}_{+}$, 
\item Either $(A,B)$ is controllable and $\Sigma_0 \in \R^{d \times d}_{++}$, or $B$ is invertible.
\end{enumerate}
\end{assumption}
Assn.~\ref{assn:lq2}(i) satisfies the compatibility condition~\eqref{eq:compatibility}. Then the HMM~\eqref{eq:hmm} becomes the linear Gaussian model
\begin{subequations}\label{eq:hmm-lq}
\begin{align}
Y_{k+1} &= AY_k + BW_k, \quad W_k \sim \normal(0, R\inv),
\\
Z_k &= Q_k^{\half} Y_k + V_k, \quad V_k \sim \normal(0, \id_d).
\end{align} 
\end{subequations}
Thus the posterior distribution of HMM~\eqref{eq:hmm-lq} is Gaussian, and is given by the Rauch--Tung--Striebel (RTS) smoother~\cite[Sec.~13.3.1]{bishop}, recalled in \App\ref{sec:app:alg}.
Further, let $\Sigma^Y_{k|k-1}$, $\Sigma^Y_{k|\dhor}$, and $\Sigma^{W,Y}_{k|\dhor}$ denote the covariance matrices of $\Gamma_{Y_k \mid Z_{0:k-1}}$, $\Gamma_{Y_k \mid Z_{0:\dhor}}$, and $\Gamma_{W_k,Y_k \mid Z_{0:\dhor}}$, respectively, for $k \in \intbox{\dhor}$, and let $\Sigma^Y_{0|-1} := \Sigma_0$.
Assn.~\ref{assn:lq2}(ii) ensures that $\Sigma^Y_{k|k-1}$ and $\Sigma^Y_{k|\dhor}$ are invertible.

The following result is a corollary of Prop.~\ref{prop:smoothing}.

\begin{proposition}\label{prop:lqr}
Suppose Assn.~\ref{assn:lq} and Assn.~\ref{assn:lq2} be true for the KL control problem~\eqref{eq:KL} and the HMM~\eqref{eq:hmm-lq}. Then:
\begin{alignat}{2}
&\text{(Value function)} \qquad & P_k &= (\Sigma^Y_{k|\dhor})\inv - (\Sigma^Y_{k|k-1})\inv, \qquad k \in \intbox{\dhor}, \label{eq:duality-P} \\
&\text{(Optimal gain)} & K_k\opt &= \Sigma^{W,Y}_{k|\dhor}\, (\Sigma^Y_{k|\dhor})\inv, \qquad k \in \intbox{\dhormo}. \label{eq:duality-K}
\end{alignat}
\end{proposition}
\begin{proof}
\App\ref{sec:app:lqr}.
\end{proof}

\section{Algorithms}
\label{sec:kl-alg}

In practical application, the actuator needs a single value of the control input at each time step. It is standard practice in the literature to use the mean of $\pi_k\opt$ for the same~\cite{patil-2024,williams-2018} as defined below
\begin{align*}
&\con_k\opt(x) :=\int \con \; \pi_k\opt(\ud \con \mid x), \quad x \in \Xcal, \;\; k \in \intbox{\dhormo}.
\end{align*}

For the KL control problem~\eqref{eq:one-step-KL-prelim},
we discuss two types of sampling algorithms to numerically approximate 
$\con_k\opt$, namely \textbf{(i)}~model predictive path integral control and \textbf{(ii)}~interacting particle systems.

\subsection{Model predictive path integral (MPPI) control}
\label{sec:alg-mppi}

MPPI is based on the {path integral representation}~\eqref{eq:vf-openloop}, which together with~\eqref{eq:pi-opt} gives the $u\opt_k(x)$ as a ratio of two expectations taken over then open loop dynamics:
\begin{align}\label{eq:u-opt-ratio}
\con_k\opt(x) = \frac{\E{\Wn_k \exp\big(-\sum_{l=k}^{\dhor} \Q_l(\bar{X}_l)\big) \bigm\vert \bar{X}_k = x }}{\E{\exp\big(-\sum_{l=k}^{\dhor} \Q_l(\bar{X}_l)\big) \bigm\vert \bar{X}_k = x}}, \quad \bar{X}_k = x.
\end{align}
MPPI uses importance sampling to estimate both expectations with $N$ simulated trajectories as described below:
\begin{subequations}\label{eq:alg-mppi}
\begin{alignat}{3}
&\text{Initialization:}
&& \quad X^i_k = x, \;\; W^i_l \iid \pibar, 
&&\quad  
k \le l \le \dhormo, \;\; 1 \le i \le N, \label{eq:alg-mppi-init}\\
&\text{Prediction:}
&& \quad X^i_{l+1} = f(X^i_l, W^i_l), \;\; 
&& \quad k \le l \le \dhormo, \;\; 1 \le i \le N, \label{eq:alg-mppi-pred}\\
&\text{Weighting:}
&& \quad \weight^i_k := \exp\Big(-\sum_{l=k}^{\dhor} \Q_l(X^i_l)\Big),
&& \quad 1 \le i \le N, \label{eq:alg-mppi-weight}\\
&\text{Control:}
&& \quad \Con_k^{(N)}(x) := \frac{\sum_{i=1}^N \weight^i_k W^i_k}{\sum_{i=1}^N \weight^i_k}. && \label{eq:alg-mppi-control}
\end{alignat}
\end{subequations}
In the implementations, only the control at the current time step $k$ is applied, and the procedure is repeated at each subsequent time step~\cite{williams-2017,patil-2024}.

\subsection{Interacting particle system (IPS) algorithm}
\label{sec:alg-ips}

The IPS algorithm approximates the posterior of the HMM~\eqref{eq:hmm} using the ensemble Rauch--Tung--Striebel (EnRTS) smoother~\cite{raanes-2016}, and obtains the control from Prop.~\ref{prop:smoothing}.
The EnRTS is a two pass algorithm: the forward pass is an Ensemble Kalman Filter (EnKF)~\cite{katzfuss-2016} which computes the filtering distribution, and the backward pass is the Rauch--Tung--Striebel smoother~\cite{raanes-2016} which computes the smoothing distribution. 
The EnRTS approximates the posterior distribution 
by an ensemble of equally weighted interacting particles.

\subsubsection{One step case}

To illustrate the steps in the IPS algorthm, we let $\dhor = 1$ and $\Gamma_{Y_0} = \delta_{x_0}$ for some $x_0 \in \Xcal$.

\textbf{Notation:} For ensembles $\{Y^i\}_{i=1}^N$ and $\{W^i\}_{i=1}^N$, we denote the empirical mean and cross-covariance by
\begin{align*}
\widehat{Y}^{(N)} := \frac{1}{N}\sum_{i=1}^N Y^i, \qquad
\Sigma^{(N)}_{WY} := \frac{1}{N-1}\sum_{i=1}^N \big(W^i - \widehat{W}^{(N)}\big)\big(Y^i - \widehat{Y}^{(N)}\big)\tp.
\end{align*}

The IPS algorithm is given by:
\begin{subequations}\label{eq:alg-ips-one-step}
\begin{alignat}{3}
&\text{Initialization:}
&& \quad W^i \iid \pibar, \quad V^i \iid \normal(0,\V_1\inv),
&& \quad 1 \le i \le N, \label{eq:alg-ips-one-step-init} \\[3pt]
&\text{Prediction:}
&& \quad Y^i = f(x, W^i), \quad Z_1^i = h_1(Y_1^i) + V^i,
&& \quad 1 \le i \le N, \label{eq:alg-ips-one-step-pred} \\[3pt]
&\text{Gain:}
&& L^{(N)} := \Sigma^{(N)}_{WY}\big(\Sigma^{(N)}_{YY}\big)\inv\Sigma^{(N)}_{YZ}\big(\Sigma^{(N)}_{ZZ}\big)\inv
&& \quad 1 \le i \le N, \label{eq:alg-ips-one-step-filter} \\[3pt]
&\text{Posterior:}
&& \quad \widetilde{W}^i = W^i + L^{(N)}\big(\msmrlz_1 - Z_1^i\big), 
&& \quad 1 \le i \le N, \label{eq:alg-ips-one-step-smooth} \\[3pt]
&\text{Control:}
&& \quad \Con^{(N)}(x) := \frac{1}{N}\sum_{i=1}^N \widetilde{W}^i. &&
\label{eq:alg-ips-one-step-control}
\end{alignat}
\end{subequations}
By Cor.~\ref{cor:open-loop}, $\Con^{(N)}(x)$ approximates $\con_0\opt(x)$ in the linear case as $N \to \infty$, and is used as a surrogate for $\con_0\opt(x)$ in the nonlinear case.
\begin{remark}[Comparison to MPPI]
The~\eqref{eq:alg-ips-one-step-init} generates the same open-loop samples as MPPI~\eqref{eq:alg-mppi-init} with $k = 0$, and the $Y^i$ in~\eqref{eq:alg-ips-one-step-pred} are same as as $X^i$ in~\eqref{eq:alg-mppi-pred}. 
However, the difference lies in the control computation. 
MPPI uses an importance sampling approximation to compute the control by re-weighting the samples $W^i$~\eqref{eq:alg-mppi-control}, and the weights are proportional to 
$\exp(-c_1(X_1^i)) = \exp(-\half|\msmrlz_1 - h_1(X_1^i)|^2_{\V_1})$
~\eqref{eq:alg-mppi-weight}.
On the other hand, IPS algorithm uses the \textit{innovations} $\msmrlz_1 - h_1(Y_1^i)$ to move the particles~\eqref{eq:alg-ips-one-step-filter}--\eqref{eq:alg-ips-one-step-smooth} while keeping the uniform weight of $\frac{1}{N}$~\eqref{eq:alg-ips-one-step-control}.
\end{remark}

\subsubsection{$\dhor$-step case.}
For $\dhor > 1$, the EnRTS~\cite{raanes-2016} applies the same two steps: a forward pass (the EnKF) propagates the ensemble through $f$ and assimilates each observation $\msmrlz_k$ as in~\eqref{eq:alg-ips-one-step-pred},~\eqref{eq:alg-ips-one-step-filter}, and a backward pass propagates the corrections from time $k+1$ to time $k$ as in~\eqref{eq:alg-ips-one-step-smooth}.
The smoother runs with an augmented state $(Y_k, W_k) \in \Xcal \times \Ucal$,
see \App\ref{sec:app:sim-details}.
The output is the smoothed ensemble $\{(Y^i_{k|\dhor}, W^i_{k|\dhor})\}_{i=1}^N$, which approximates the posterior:
\begin{align*}
\Gamma_{Y_k, W_k \mid Z_{0:\dhor}}(\cdot \mid \msmrlz_{0:\dhor}) \approx \frac{1}{N}\sum_{i=1}^N \delta_{(Y^i_{k|\dhor},\, W^i_{k|\dhor})}, \quad k \in \intbox{\dhormo}.
\end{align*}

\textbf{Notation:} Let $k,k' \in \intbox{\dhormo}$ with $k \le k'$. For ensembles $\{Y^i_{k|k'}\}_{i=1}^N$ and $\{W^i_{k|k'}\}_{i=1}^N$, we denote the empirical mean and cross-covariance by
\begin{align*}
\widehat{Y}^{(N)}_{k|k'} := \frac{1}{N}\sum_{i=1}^N Y^i_{k|k'}, \qquad
\Sigma^{WY,(N)}_{k|k'} := \frac{1}{N-1}\sum_{i=1}^N \big(W^i_{k|k'} - \widehat{W}^{(N)}_{k|k'}\big)\big(Y^i_{k|k'} - \widehat{Y}^{(N)}_{k|k'}\big)\tp.
\end{align*}


\textbf{Control.}
The computations below use only the empirical moments of the smoothed ensemble, that is, a Gaussian approximation of the posterior. Define
\begin{align}\label{eq:alg-clg-K}
K_k^{(N)} := \Sigma^{W,Y,(N)}_{k|\dhor}\big(\Sigma^{Y,(N)}_{k|\dhor}\big)\inv, \quad k \in \intbox{\dhormo}.
\end{align}

There are three ways to compute an approximation of $\con_k\opt(x)$:
\begin{enumerate}
    \item \textbf{Conditional mean (CM).} Using~\eqref{eq:duality-opt-con}, $\con_k\opt(x) = \E{W_k \mid Y_k = x, Z_{0:\dhor} = \msmrlz_{0:\dhor}}$.  The CM method approximates this using the formula for conditional mean of a Gaussian:
    \begin{align}\label{eq:alg-cm}
    \Con^{(N)}_{k,\text{CM}}(x) := \mu^{W,(N)}_{k|\dhor} + K_k^{(N)}\big(x - \mu^{Y,(N)}_{k|\dhor}\big), \quad k \in \intbox{\dhormo}.
    \end{align}
    \item \textbf{Closed-loop gain (CLG).} This method is motivated by Prop.~\ref{prop:lqr}, which states that $\Sigma^{W,Y}_{k|\dhor}(\Sigma^{Y}_{k|\dhor})\inv = K_k\opt$ in the LQ case. This method is useful when $\pibar$ is Gaussian, and $c_k$ is quadratic about an equilibrium $(x_{\text{eq}}, \con_{\text{eq}})$ of $f$:
    \begin{align}\label{eq:alg-clg}
    \Con^{(N)}_{k,\text{CLG}}(x) := \con_{\text{eq}} + K_k^{(N)}\big(x - x_{\text{eq}}\big), \quad k \in \intbox{\dhormo}.
    \end{align}
    \item \textbf{Open loop (OL).} With $\Gamma_{Y_0} = \delta_x$, Cor.~\ref{cor:open-loop} gives $\con_0\opt(x) = \E{W_0 \mid Z_{0:\dhor} = \msmrlz_{0:\dhor}}$. This is approximated by the empirical mean at time $k=0$:
    \begin{align}\label{eq:alg-ol}
    \Con^{(N)}_{0,\text{OL}}(x) := \mu^{W,(N)}_{0|\dhor}, \quad \text{with } \Gamma_{Y_0} = \delta_x.
    \end{align}
    For $\dhor = 1$, this is same as~\eqref{eq:alg-ips-one-step}.
    The OL method gives the control only at the current state, so the smoother is rerun at each time step in receding-horizon fashion, as in model predictive control. When applying it to the LQ model, as per Assn.~\ref{assn:lq2}, $B$ needs to be invertible.
\end{enumerate}

\subsection{Error analysis for linear quadratic control}
\label{sec:alg-error}

From Prop.~\ref{prop:lqr}, $\con_0\opt(x_0) = K_0\opt x_0$ for the LQ case.
The error metric used is the mean squared error (m.s.e.) in the control:
\begin{align*}
\mse(\Con,*) := \E{\big|\Con^{(N)}_{0,*}(x_0) - K_0\opt x_0\big|^2}, \quad * \in \{\text{MPPI}, \text{OL}, \text{CM}, \text{CLG}\},
\end{align*}
where MPPI is given by~\eqref{eq:alg-mppi} and the OL, CM, CLG by~\eqref{eq:alg-ol}, \eqref{eq:alg-cm} and~\eqref{eq:alg-clg} respectively.

In this section, we give bounds on $\mse(\Con,\text{OL})$ and $\mse(\Con,\text{MPPI})$. The CM and CLG methods are studied numerically in Sec.~\ref{sec:num-error-analysis}.

\begin{assumption}\label{assn:numerical}
\begin{enumerate}
\item \textbf{Covariance inflation:} for a fixed $\infl > 0$, the forward pass of the EnRTS replaces $\Sigma^{Y,(N)}_{k+1|k}$ by $\Sigma^{Y,(N)}_{k+1|k} + \infl \id_d$, for $k \in \intbox{\dhormo}$.
\item $Q_k \succ 0$ for $k \in \intbox{\dhor}$, and $B$ is invertible.
\item There exists $\contr = \contr(A,B,R,\dhor,N) > 0$ such that
\begin{align*}
\eucnorm{(\Sigma^{Y,(N)}_{k+1|k})\inv \Sigma^{Y,(N)}_{k+1|k+1}} \le \contr, \quad k \in \intbox{\dhormo}.
\end{align*}
\end{enumerate}
\end{assumption}
Covariance inflation is standard for ensemble methods~\cite[Sec.~5.4]{ott-2004}, \cite[Sec.~3.5]{kelly-2014}, \cite[Pg. 106]{kodylaw}, \cite[Sec.~6.1]{stuart-2017}, \cite[Sec.~4.4.2]{carrassi-2018}.
Item~(iii) is satisfied by the analytical covariances. 
and we verified~(iii) numerically in  our experiments.

\begin{proposition}\label{prop:enrts-bounds}
Suppose that Assn.~\ref{assn:lq}, Assn.~\ref{assn:lq2} and Assn.~\ref{assn:numerical} hold, and let $N > 1$ and $\dhor \ge 1$.
Then there exist constants $\bound, \bvec \ge 1$ and $\bbias,\bound_\mu \ge 0$, which depend only on $\eucnorm{\Amatrix}$, $\eucnorm{\Bmatrix}$, $\eucnorm{\Rinvmatrix}$, $\eucnorm{Q}$, $\eucnorm{Q\inv}$, $\cdnno(Q^{1/2})$ and $ \eucnorm{(\Bmatrix \Rinvmatrix \Bmatrix\tp)\inv}$, and additionally, $\bbias,\bvec,\bound_{\mu}$ depend on $\dhor$, and $\bvec,\bound_{\mu}$ on $|x_0|$ with $\bound_\mu$ proportional to $|x_0|$, such that
\begin{equation}\label{eq:smoothing-bounds}
\mse(\Con,\text{OL}) \le
\underbrace{\max\{1, \infl^{-4}\}\, \max\{1, \contr\}^{2(\dhor-1)}\, \mathsf{S}_N}_{\text{sampling error}}
\; + \;
\underbrace{\bbias^{2}\, \bound_\mu^{2}\, \infl^{2}}_{\text{inflation bias}},
\end{equation}
where
\begin{equation*}
\mathsf{S}_N := \bvec^{2}\, \bound^{\,\dhor+1}\, \dhor^5\, \frac{d^2}{N-1}\left(1 + \frac{d^2}{N-1}\right)^{2(\dhor+1)}.
\end{equation*}
Moreover, there exist constants $\bound_1 > 0$ and $\bound_2 > 1$ such that
\begin{equation}\label{eq:mppi-bounds}
\mse(\Con,\text{MPPI}) \ge \frac{d\,\bound_1}{N}\, \bound_2^{d\dhor}.
\end{equation}
\end{proposition}
\begin{proof}
\App\ref{sec:app:enrts-bounds}.
\end{proof}

Four features of~\eqref{eq:smoothing-bounds} are worth noting.
\textbf{(i)} The constants depend on the model only through spectral norms, which do not grow with $d$ (e.g., $\eucnorm{\id_d} = 1$), so the dependence on $d$ is explicit. It is polynomial, and the right hand side of~\eqref{eq:smoothing-bounds} can be controlled by letting $N = \Ocal(d^2)$. In contrast, the lower bound~\eqref{eq:mppi-bounds} for MPPI grows exponentially in $d$, which reflects the weight degeneracy of importance sampling.
\textbf{(ii)}
Covariance inflation regularizes the inverses in the EnRTS. The price is the second term in~\eqref{eq:smoothing-bounds}, so for a fixed $\infl > 0$ the error does not vanish in general. This bias is $O(\infl)$, with a constant that depends on neither $\infl$, $d$ nor $N$, and it vanishes when $x_0 = 0$. The sampling error, in contrast, may grow as $\infl \to 0$, by at most the factor $\infl^{-4}$. The bound~\eqref{eq:smoothing-bounds} is therefore a bias--variance trade-off. If $\contr$ is bounded uniformly in $\infl$ and $N$, and $d$ and $\dhor$ are fixed, any choice $\infl(N)$ with $\infl(N) \to 0$ and $N \infl(N)^4 \to \infty$ as $N \to \infty$ makes the error vanish as $N \to \infty$ (Cor.~SM~5.8 in supplementary material). 
Numerical results illustrating the bounds~\eqref{eq:smoothing-bounds} and~\eqref{eq:mppi-bounds} are given in Sec.~\ref{sec:num-error-analysis}.
\textbf{(iii)} Both bounds grow exponentially in $\dhor$. This behaviour is noted in the literature on error analyses of discrete-time ensemble methods~\cite[Sec.~1]{delmoral-2021-1d},~\cite[Thm.~2.4]{calvello-2026}; it is only in a recent paper that this has been addressed~\cite{delmoral-2026-discrete}. In our work, it arises from repeated use of the triangle inequality, which also makes~\eqref{eq:smoothing-bounds} conservative. We fix $\dhor$ and focus on the dependence on $d$.
\textbf{(iv)} For the EnKF in the linear Gaussian setting, the ensemble mean and covariance are known to converge at rate $1/\sqrt{N}$~\cite{legland-2009,delmoral-2021-1d,calvello-2026,delmoral-2026-discrete}, but these results do not track the dependence on $d$, and for ensemble smoothers only convergence without a rate is known~\cite{mandel-2019}. The bound~\eqref{eq:smoothing-bounds} makes the dependence on both $N$ and $d$ explicit for the EnRTS.

\subsection{Comparison with related approaches}
\label{sec:alg-comparison}

The idea of solving KL control problems by sampling from an HMM is not new~\cite{todorov-2008,toussaint-2009,kappen-2012,rawlik-2013,levine-2018}.
These works compute the value function with the backward pass of the Mayne--Fraser (two-filter) smoother~\cite[Sec.~2.3]{kitagawa-2023}, which propagates a function, specifically, the likelihood in~\eqref{eq:duality-vf}, rather than a probability measure.
Sampling-based implementations of this backward pass therefore need significant modification~\cite[Sec.~4b]{cosme-2012},~\cite{doucet-2009},~\cite[Ch.~8.3]{sarkka}. Importance sampling implementations are given in~\cite{doucet-2009,kitagawa-2023}, but to the best of our knowledge no interacting particle version exists.
The RTS is form used in our work is the more preferred form in data assimilation~\cite[Ch.~8.3]{sarkka},\cite[Ch.~13.3]{bishop}, and it makes the EnRTS possible.
These works also assume that $\rhopi[k](\cdot \mid x)$ has a density, which is a restrictive assumption (Rmk.~\ref{rmk:kashima}).

A closely related approach appears in~\cite{maoutsa-2022}, where the continuous-time KL control problem is converted into the two-filter form of the smoother.
To keep the problem tractable,~\cite{maoutsa-2022} avoids solving the backward equation and instead computes the score function of the filtering density.
This works well in continuous time, but its extension to discrete time is not straightforward, because the method requires samples from the backward system.

Interacting particle methods have also been used for model predictive control (MPC)~\cite{deshpande-2024,bakolas-2026,kurosawa-2025}.
In~\cite{deshpande-2024}, a deterministic optimal control problem with nonlinear dynamics and quadratic costs is considered, and its optimal state and control trajectory is shown to be the maximum a posteriori (MAP) smoothing estimate of the HMM~\eqref{eq:hmm}~\cite[Thm.~1]{deshpande-2024}. 
This is an application of the classical Moving Horizon Estimation (MHE)--MPC duality~\cite[Ch.~3]{rawlings-mayne}.
The posterior density is approximated with an ensemble Kalman smoother (EnKS) under a Gaussian approximation.
Our approach differs in two respects.
\textbf{(i)} In our work, the state costs are only assumed measurable, rather than quadratic.
\textbf{(ii)} We use the smoothed ensemble to approximatea feedback control law~\eqref{eq:duality-opt-con}, rather than the MAP estimate at $k=0$ recomputed at eacg time in receding-horizon fashion as in~\cite{deshpande-2024}. In particlar, the main result~\cite[Thm.~1]{deshpande-2024} is captured in Cor.~\ref{cor:open-loop}.

\section{Numerical examples}
\label{sec:kl-num-results}

Sec.~\ref{sec:num-error-analysis} studies how the errors depend on $d$ for LQ problems, and Sec.~\ref{sec:kl-ivp} applies the IPS algorithm to a nonlinear system.

\subsection{Dependence on dimension}
\label{sec:num-error-analysis}

\begin{figure}
\centering
\includegraphics[width=0.8\linewidth]{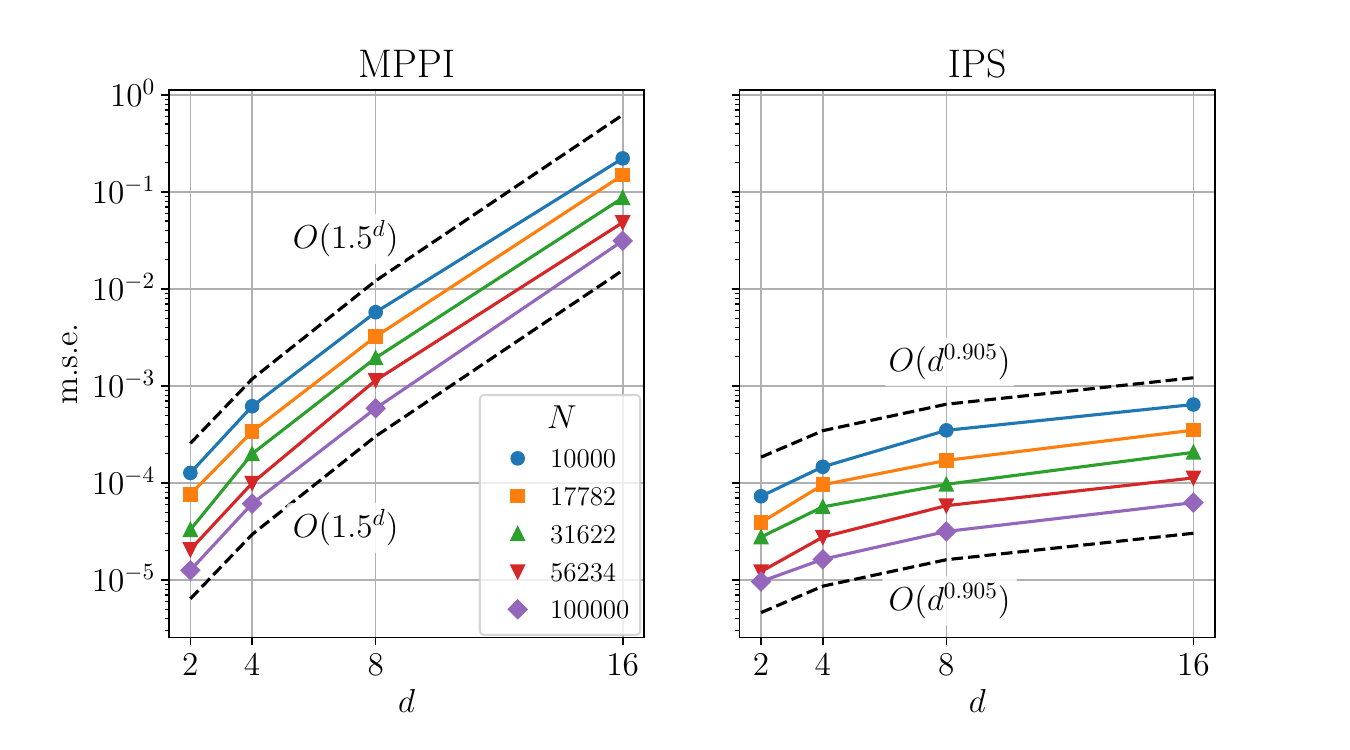}
\caption{Mean squared error of the IPS (OL method) and MPPI algorithms as a function of $d$, for $A = B = \id_d$. As predicted by Prop.~\ref{prop:enrts-bounds}, the error of the IPS algorithm grows polynomially in $d$ and that of MPPI exponentially.}
\label{fig:mppi}
\end{figure}

\paragraph{Comparison with MPPI}
Fig.~\ref{fig:mppi} compares $\mse(\Con,\text{OL})$ and $\mse(\Con,\text{MPPI})$ for the setting of~\eqref{eq:mppi-bounds}: $A = B = \id_d$ and $Q_k = \id_d$. We set $\dhor = 3$ and $x_0 = 0$.
The dimension ranges as $d \in \{2,4,8,16\}$, $N$ ranges from $10^4$ to $10^5$, and each error is averaged over $100$ runs.
As predicted by Prop.~\ref{prop:enrts-bounds}, the error of the IPS algorithm grows polynomially in $d$, 
at a rate of about $d^{0.9}$, far below the upper bound in~\eqref{eq:smoothing-bounds}, 
while that of MPPI grows exponentially, at a rate of about $1.5^d$.
The exponential growth is caused by weight degeneracy: as $d$ increases, most weights are close to zero, and the effective sample size (ess) drops to about $1\%$ or less.
The MPPI curve grows slower than the lower bound~\eqref{eq:mppi-bounds} because the the weight collapse causes the sample variance to underestimates the true variance~\cite[Sec.~11.1.4]{bishop}.
Introducing a temperature, i.e., dividing the cost by a large constant, mitigates the weight collapse but changes the optimal control problem, so we do not use it.

\paragraph{Feedback methods for $\mathrm{rank}(B) = 1$}
Next we consider a random system in the controllable canonical form: $A$ has ones on the superdiagonal, i.i.d.\ $\normal(0,1)$ entries in its last row and zeros elsewhere, and $B = (0,\ldots,0,1)\tp$.
Since $\mathrm{rank}(B) = 1$, this system is excluded by the assumptions of~\cite{kashima-2022} (Rmk.~\ref{rmk:kashima}), and the OL method does not apply. Thus we use the CM and CLG methods.
We take $Q_k = \id_d$, $R = 1$, $\dhor = 10$ and $x_0 \sim \normal(0,\id_d)$.
Besides $\mse(\Con,*)$ from Sec.~\ref{sec:alg-error}, we report the m.s.e. in the gain~\eqref{eq:alg-clg-K} and in the solution of the Riccati equation~\eqref{eq:rde}, which, following Prop.~\ref{prop:lqr}, is approximated by
\begin{align}\label{eq:alg-clg-P}
P_k^{(N)} := \big(\Sigma^{Y,(N)}_{k|\dhor}\big)\inv - \big(\Sigma^{Y,(N)}_{k|k-1}\big)\inv, \quad k \in \intbox{\dhor}.
\end{align}
The formulas for the m.s.e. are given by
\begin{align*}
\mse(P) := \E{\| P_0 - P_0^{(N)} \|^2_F}, \qquad \mse(K) := \E{\| K_0\opt - K_0^{(N)} \|^2_F}.
\end{align*}

\begin{figure}
\centering
\includegraphics[width=0.7\linewidth]{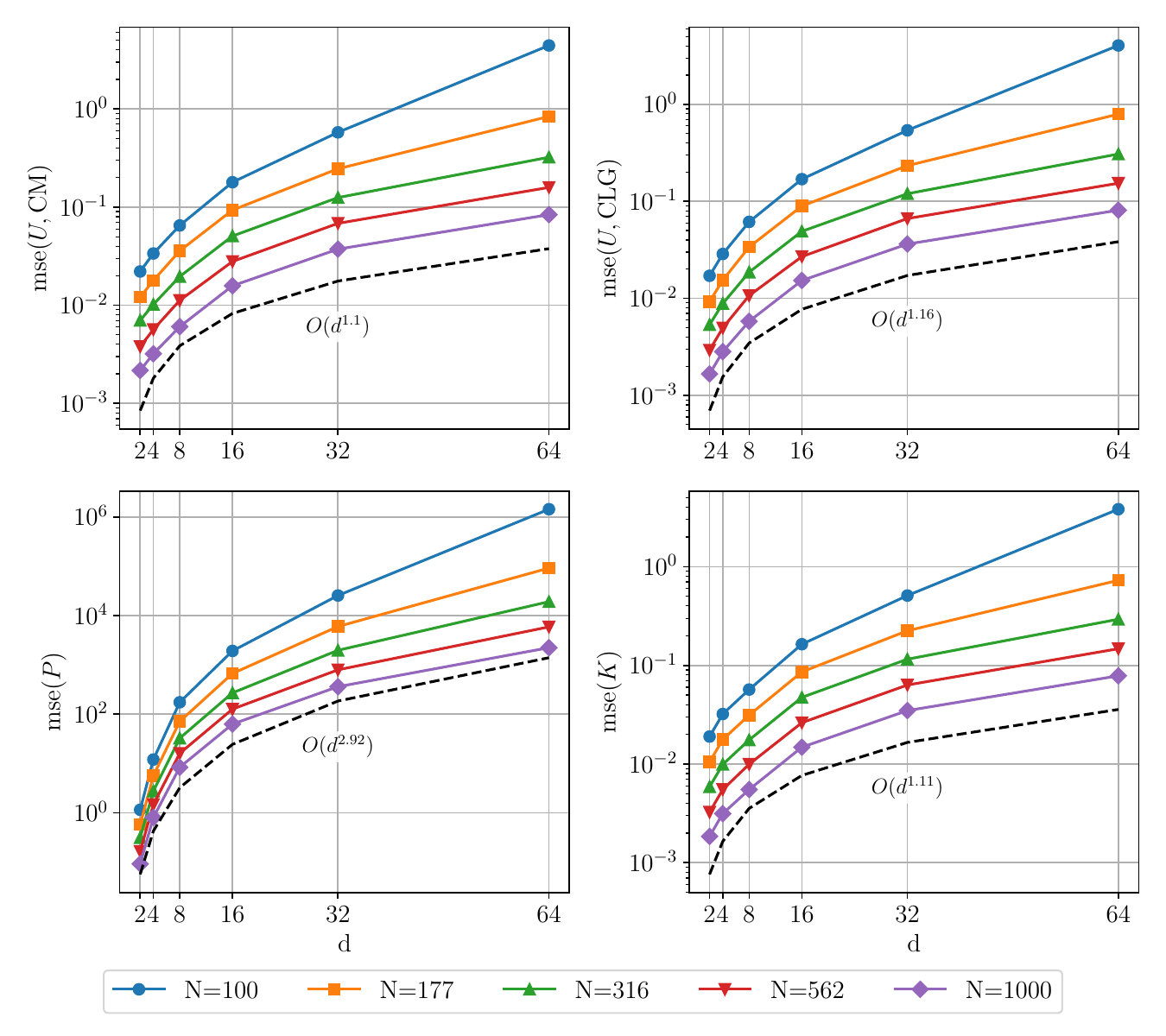}
\caption{Mean squared errors of the CM and CLG methods (~\eqref{eq:alg-cm} and~\eqref{eq:alg-clg} resp.), of the gain $K_0^{(N)}$~\eqref{eq:alg-clg-K}, and of the Riccati solution $P_0^{(N)}$~\eqref{eq:alg-clg-P}, as functions of $d$ for random controllable systems with $\mathrm{rank}(B) = 1$. 
The CM and CLG method share the same computation for the Riccati solution and gain, and only differ in how they compute the point estimate of the optimal control.}
\label{fig:random}
\end{figure}

The dimension $d$ varies from $2$ to $64$ and $N$ from $100$ to $1000$, and the errors are averaged over $100$ systems and $100$ runs per system.
Fig.~\ref{fig:random} shows that all four errors grow polynomially in $d$. 
For fixed $d$, all four errors decay as $\Ocal(1/N)$ (see Sec.~SM7 of supplementary material).

\subsection{Inverted pendulum on a cart}
\label{sec:kl-ivp}

\begin{figure}
\centering
\includegraphics[scale=0.5]{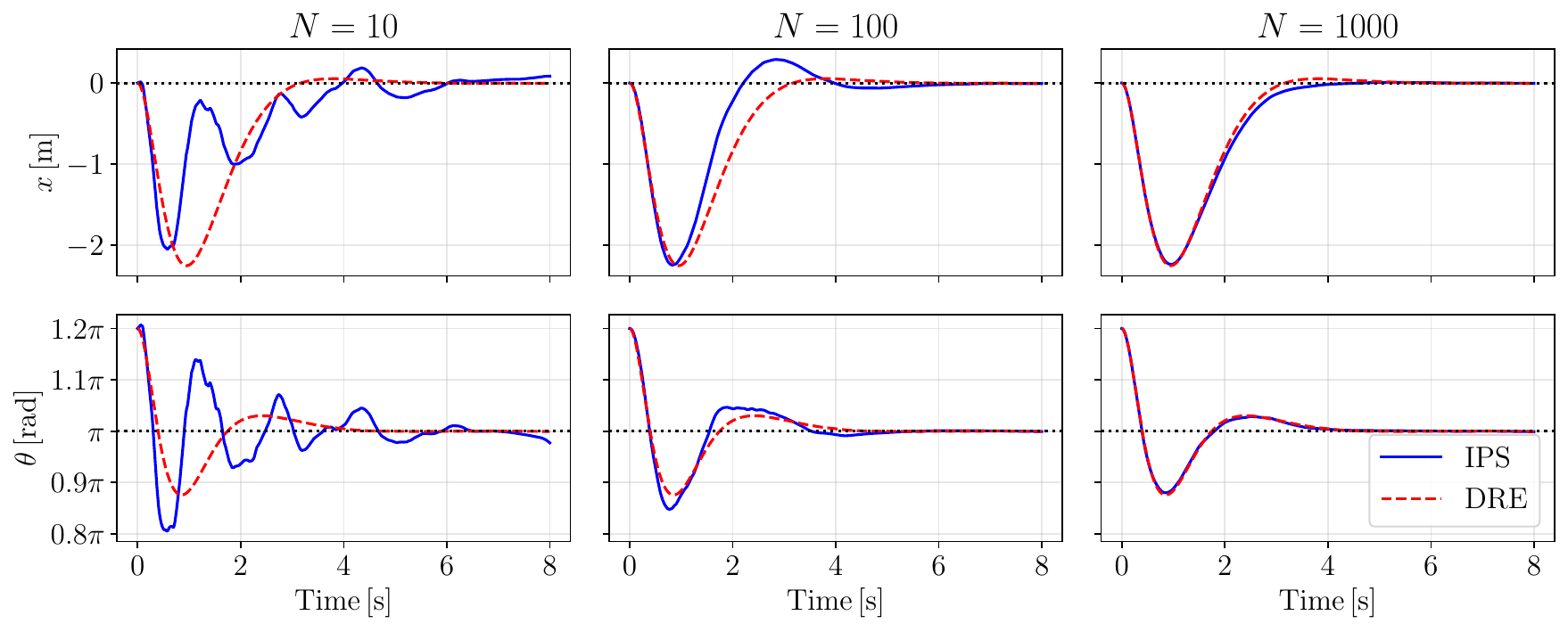}
\caption{Closed-loop trajectories of the inverted pendulum on a cart under the IPS algorithm with $N = 10, 100, 1000$, compared with the DRE controller.}
\label{fig:kl-ivp}
\end{figure}

We apply the IPS algorithm (CLG method) to the inverted pendulum on a cart, with state $(\theta, x, \dot{\theta}, \dot{x})$, where $\theta \in \mathbb{S}^1$ is the angle of the pole measured from the stable equilibrium and $x \in \R$ is the displacement of the cart.
The objective is to stabilize the unstable equilibrium $(\pi,0,0,0)$ with full state feedback.
As a benchmark comparison, the system is linearized at this equilibrium and an LQR problem is formulated and solved~\cite[Ch.~3.2]{tedrake-notes}. We label this controller as \textit{DRE}.
Fig.~\ref{fig:kl-ivp} shows that the IPS algorithm stabilizes the system with as few as $N = 10$ particles. 
See \App\ref{sec:app:kl-ivp} for details.


\section{Conclusions}

In this paper, we convert the nonlinear KL control problem into a dual smoothing problem. In general, any nonlinear algorithm may be used to approximate the posterior distribution.
The proposed IPS algorithm approximates the smoothing solution using an EnRTS. 

The algorithm is useful for high-dimensional settings to solve the Riccati equation.
The error analysis results presented in Prop.~\ref{prop:enrts-bounds} motivate the use of IPS algorithm for nonlinear high-dimensional settings due to its potential to be more sample efficient than MPPI. 

We suggest following directions for future work:
\textbf{(i)} As stated currently, the algorithm involves a matrix inverse which is computationally intensive at higher dimensions. Relaxing this requirement will enable deployment to applications like control of partial differential equations.
\textbf{(ii)} The  algorithm assimilates observations over the entire time horizon and gets computationally intensive for longer time horizons. Exploring the idea of convergence to a steady state is a promising direction to address this.


\bibliographystyle{siamplain}
\bibliography{tex_files/references/v2.bib}

\appendix
\section{Proofs of the statements}
\subsection{Gibbs variational formula}
\label{sec:app:gibbs}

\begin{lemma}\label{lemma:gibbs}
Let $\rhobar \in \Pcal(\Xbb)$, and $c : \Xcal \to [0,\infty)$ be measurable, with $\nrho := \rhobar(e^{-c})$.
Then $\nrho \in (0,1]$, and the measure
\begin{align*}
\rho\opt(\ud x) := (\nrho)\inv \; \exp(-c(x))\, \rhobar(\ud x)
\end{align*}
is a probability measure with $\rho\opt \ll \rhobar \ll \rho\opt$. For every $\rho \in \Pcal(\Xbb)$ with $\rho \ll \rhobar$,
\begin{align}\label{eq:gibbs-identity}
\Div{\rho}{\rhobar} + \rho(c) = \Div{\rho}{\rho\opt} - \log \nrho.
\end{align}
Hence $\rho\opt$ minimizes $\rho \mapsto \Div{\rho}{\rhobar} \;+ \; \rho(c)$, and the minimum value is $-\log \nrho$.
\end{lemma}
\begin{proof}
Since $0 < e^{-c} \le 1$, $\rhobar(e^{-c}) \le 1$. Next, $\rhobar(e^{-c}) > 0$ since $e^{-c(x)} > 0$ for all $x \in \Xcal$ and $\rhobar$ is a probability measure.
Since $\frac{\ud \rho\opt}{\ud \rhobar}(x) = (\nrho)\inv e^{-c(x)} > 0$ for all $x \in \Xcal$, so $\rho\opt\ll\rhobar\ll\rho\opt$.
Then the chain rule for Radon--Nikodym derivatives~\cite[Ch.~10]{resnick} gives
\begin{align*}
    \log \frac{\ud \rho}{\ud \rhobar}(x) + c(x) = \log \frac{\ud \rho}{\ud \rho\opt}(x) - \log \nrho, \quad \rho-\text{a.s.} \;\; x \in \Xcal.
\end{align*}
Integrating with respect to $\rho$ gives~\eqref{eq:gibbs-identity}, where the integrals are well defined because $c \ge 0$ and $\rho \ll \rhobar\ll \rho\opt$ implies that both KL divergences are non-negative~\cite[Ch.~1]{dupuis}.
The last claim follows since $\Div{\rho}{\rho\opt} \ge 0$, with equality if and only if $\rho = \rho\opt$.
\end{proof}

\subsection{Proof of Prop.~\ref{prop:dp-one-step-prelim}}
\label{sec:app:proof-dp-onestep}

Fix $x_0 \in \Xcal$, let $F := f(x_0,\cdot)$, and write $\rho^{\pi}$ and $\rhobar$ for $\rho^{\pi}(\cdot \mid x_0)$ and $\rhobar(\cdot \mid x_0)$ respectively.

\textbf{Step 1 (lower bound).}
For $\pi \in \Pi$, $\rho^{\pi} \ll \rhobar$ by Prop.~\ref{prop:kernel-one-step-prelim}, so Lemma~\ref{lemma:gibbs} gives
\begin{align*}
\KL(\pi; c_1, x_0) = \Div{\rho^{\pi}}{\rho\opt} - \log \rhobar(e^{-c_1}) \ge -\log \rhobar(e^{-c_1}),
\end{align*}
with equality if and only if $\rho^{\pi} = \rho\opt$.

\textbf{Step 2 (attainment).}
By~\cite[Thm.~5.5.1]{resnick}, $\npi_0 = \rhobar(e^{-c_1})$, so Lemma~\ref{lemma:gibbs} gives $\npi_0 \in (0,1]$.
Hence $\pi\opt(\cdot \mid x_0)$ in~\eqref{eq:pi-opt-one-step-prelim} is a valid probability measure with $\pi\opt(\cdot \mid x_0) \ll \pibar$.
For $\Bsf \in \B(\Xcal)$,~\cite[Thm.~5.5.1]{resnick} gives
\begin{align*}
\rho^{\pi\opt}(\Bsf) = \frac{1}{\npi_0}\int \ind{F(\con) \in \Bsf}\, e^{-c_1(F(\con))}\, \pibar(\ud \con) = \frac{1}{\npi_0}\int_{\Bsf} e^{-c_1(x)}\, \rhobar(\ud x) = \rho\opt(\Bsf).
\end{align*}

By Steps 1 and 2, $\pi\opt$ is the optimal policy, and $v_0(x_0) = c_0(x_0) - \log \npi_0$ follows from~\eqref{eq:gibbs-identity}.


\subsection{Proof of Prop.~\ref{prop:dp} and of~\eqref{eq:vf-openloop}}
\label{sec:app:prop-dp}
\label{sec:app:dp-openloop}
For $k \in \intbox{\dhormo}$ define
\begin{subequations}\label{eq:DPcost}
\begin{align}
& \J_k(\pi_{k:\dhormo}; x):= \E{  \sum_{l=k}^{\dhormo}  \Q_l(X_l)  + \Div{\rhopi[k](\cdot \mid X_l)}{\rhobar[l](\cdot \mid X_l)} + \Q_{\dhor}(X_{\dhor})} \\
\text{s.t.}& \quad X_{l+1} = f(X_l,\Con_l), \;\;\; \Con_l \sim \pi_l(\cdot \mid X_l), \quad k \le l \le \dhormo, \;\; \text{and} \;\; X_k = x.
\end{align}
\end{subequations}
and set $\J_{\dhor}(x) := c_{\dhor}(x)$.
Then $v_k(x) = \inf_{\pi_{k:\dhormo} \in \Pi^{\dhor-k}} \J_k(\pi_{k:\dhormo}; x)$ for $k \in \intbox{\dhormo}$.

Let $\phi_{\dhor} := c_{\dhor}$ and consider the backward recursion
\begin{align}\label{eq:phi-rec}
\phi_k(x) := c_k(x) - \log \nphi_k(x), \qquad \nphi_k(x) := \pibar\big(e^{-\phi_{k+1}(f(x,\cdot))}\big), \quad k \in \intbox{T-1},
\end{align}
Using backward induction: Tonelli theorem implies that $\phi_k$ is measurable, and Lemma~\ref{lemma:gibbs} gives that $\phi_k$ finite and nonnegative, since $\npi_k(x) \in (0,1]$.
The base case $k = \dhor$ is easily verified since $\phi_{\dhor} = c_{\dhor}$.

Hence Prop.~\ref{prop:dp-one-step-prelim}, 
gives
\begin{align}\label{eq:one-step-ineq}
c_k(x) + \KL(\pi; \phi_{k+1}, x) \ge \phi_k(x), \qquad x \in \Xcal, \quad \pi \in \Pi,
\end{align}
and the equality in~\eqref{eq:one-step-ineq} holds for $\pi_k^{\phi}(\ud \con \mid x) := (\nphi(x))\inv \exp(-\phi_{k+1}(f(x,\con))) \pibar(\ud \con)$.

Now to characterize the optimum of $\J_k$, we claim that, for $k = \dhor, \ldots, 0$,
\begin{align}\label{eq:dp-induction}
\J_k(\pi_{k:\dhormo}; x) \ge \phi_k(x) = \J_k(\pi^{\phi}_{k:\dhormo}; x), \quad \pi_{k:\dhormo} \in \Pi^{\dhor-k}, \;\; x \in \Xcal.
\end{align}

We use backward induction to prove the claim. For $k = \dhor$, $\J_{\dhor} = \phi_{\dhor} = c_{\dhor}$ by definition.
Now suppose~\eqref{eq:dp-induction} holds at $k+1$. Then
\begin{align}
\J_k(\pi_{k:\dhormo}; x)
&= c_k(x) + \KL\big(\pi_k; \J_{k+1}(\pi_{k+1:\dhormo}; \cdot), x\big) \label{eq:bw-induc-1}\\
&\ge c_k(x) + \KL(\pi_k; \phi_{k+1}, x) \ge \phi_k(x), \label{eq:bw-induc-2}
\end{align}
where~\eqref{eq:bw-induc-1} follows from the Markov property of~\eqref{eq:MP} and the tower property, and~\eqref{eq:bw-induc-2} follows from the induction hypothesis and~\eqref{eq:one-step-ineq}.
For $\pi_{k:\dhormo} = \pi^{\phi}_{k:\dhormo}$, both inequalities in~\eqref{eq:bw-induc-2} are equalities: the first by~\eqref{eq:dp-induction}, and the second by the definition of $\pi^{\phi}_k$.
This proves~\eqref{eq:dp-induction} holds at $k$.

By ~\eqref{eq:dp-induction} and~\eqref{eq:vf-defn}, $v_k = \phi_k$ for all $k \in \intbox{\dhor}$.
Hence $\nphi_k = \npi_k$, and $\pi^{\phi}_k$ coincides with $\pi\opt_k$ in~\eqref{eq:pi-opt}; in particular,~\eqref{eq:pi-opt} is a well-defined admissible policy, and~\eqref{eq:dp-induction} shows that it is the optimal policy of~\eqref{eq:KL}.
Then,~\eqref{eq:one-step-ineq} gives
\begin{align*}
c_k(x) + \KL(\pi; v_{k+1}, x) \ge v_k(x), \qquad \pi \in \Pi, \;\; x \in \Xcal,
\end{align*}
with equality for $\pi = \pi^{\phi}_k = \pi\opt_k$, so the minimum in~\eqref{eq:dp-v} is attained at $\pi\opt_k$ and equals $v_k(x)$, which proves~\eqref{eq:dp-v}. Finally,~\eqref{eq:phi-rec} implies $v_k = c_k - \log \npi_k$.

Finally, by the transformation theorem, $e^{-v_k(x)} = e^{-c_k(x)}\, \E{e^{-v_{k+1}(f(x,\Wn_k))}}$.
Iterating from $k = \dhor$ and using the tower property for the open-loop dynamics~\eqref{eq:noise-dynamics} gives~\eqref{eq:vf-openloop}.

\subsection{Proof of Prop.~\ref{prop:smoothing}}
\label{sec:app:proof-smoothing}

From~\eqref{eq:compatibility} we see $\Gamma_{Y_{k+1}\mid Y_k}(\cdot \mid y)=\rhobar(\cdot \mid y)$. Hence, 
\begin{align*}
	\E{\ind{Y_{k+1 : \dhor} \,\in\, \Asf} \mid Y_k = y} = 
	\E{\ind{X_{k+1 : \dhor} \,\in\, \Asf} \mid X_k = y}, \;\; \Asf \in \B(\Xcal^{\dhor-k}), \;\; y \in \Xcal, \;\; k \in \intbox{\dhormo}.
\end{align*}
Let $C_l := (2\pi)^{-p/2} (\det \V_l)^{1/2}$, so that $\gamma_{Z_l \mid Y_l}(\msmrlz_l \mid y) = C_l\, e^{-c_l(y)}$.

\textbf{(i) Value function.}
Under the structure of HMM~\eqref{eq:hmm},
given $Y_{k:\dhor}$, the random variables $Z_{k:\dhor}$ are independent. Thus $\gamma_{Z_{k:\dhor} \mid Y_{k:\dhor}}(z_{k:\dhor} \mid y_{k:\dhor}) = \prod_{l=k}^{\dhor} \gamma_{Z_l \mid Y_l}(z_l \mid y_l)$. This gives:
\begin{align*}
\gamma_{Z_{k:\dhor} \mid Y_k}(\msmrlz_{k:\dhor} \mid x)
&= \int_{\Xcal^{\dhor-k}} \prod_{l=k}^{\dhor} \gamma_{Z_l \mid Y_l}(\msmrlz_l \mid y_l)\, \Gamma_{Y_{k+1:\dhor} \mid Y_k}(\ud y_{k+1:\dhor} \mid x) \\
&= \Big(\prod_{l=k}^{\dhor} C_l\Big)\, \E{\exp\Big(-\sum_{l=k}^{\dhor} c_l(\bar{X}_l)\Big) \Bigm\vert \bar{X}_k = x}
= \Big(\prod_{l=k}^{\dhor} C_l\Big)\, e^{-v_k(x)},
\end{align*}
where the last equality follows from~\eqref{eq:vf-openloop}. This gives~\eqref{eq:duality-vf} with $\nval_k := \prod_{l=k}^{\dhor} C_l$.

\textbf{(ii) Optimal policy.}
For~\eqref{eq:hmm}, let $Z' := Z_{0:\dhor}$ and $\Zcal' := \Zcal^{\dhor+1}$, and let $g(z \mid y,w) := \gamma_{Z' \mid Y_k,W_k}(z \mid y,w)$ for $(z,y,w) \in \Zcal' \times \Xcal \times \Ucal$, \;$k \in \intbox{\dhormo}$.

\begin{lemma}\label{lemma:bayes-kernel}
The map given by
\begin{align}\label{eq:bayes-kernel}
\mu(\Asf \mid y,z) := \frac{\int_{\Asf} g(z \mid y,w)\, \Gamma_{W_0}(\ud w)}{\int_{\Ucal} g(z \mid y,w')\, \Gamma_{W_0}(\ud w')}, \quad \Asf \in \B(\Ucal), \;\; y \in \Xcal, \;\; z \in \Zcal',
\end{align}
is a version of the conditional law of $W_0$ given $(Y_0,Z') = (y,z)$. 
\end{lemma}
\begin{proof}
Let $\Leb$ denote the Lebesgue measure on $\Zcal'$.
Since the observation noise is Gaussian and independent of $(Y_0, W_{0:\dhormo})$, the density $g$ exists, is bounded and measurable, 
hence $\mu$ is a well-defined probability kernel.
Since $W_k$ is independent of $Y_k$, $\Gamma_{Y_k,W_k}=\Gamma_{Y_k} \otimes \Gamma_{W_k}$~\cite[Thm.~8.5, Lemma~8.6]{kallenberg}.
Therefore, for $\Asf \in \B(\Ucal)$, $\Bsf \in \B(\Xcal)$ and $\Csf \in \B(\Zcal')$, the disintegration theorem~\cite[Thm.~8.5]{kallenberg} and Tonelli theorem give
\begin{align}\label{eq:bayes-joint}
\Pbb(W_k \in \Asf, Y_k \in \Bsf, Z' \in \Csf) = \int_{\Bsf}\int_{\Csf} \Big(\int_{\Asf} g(z \mid y,w)\, \Gamma_{W_k}(\ud w)\Big)\, \Leb(\ud z)\, \Gamma_{Y_k}(\ud y).
\end{align}
With $\Asf = \Ucal$, this shows that $\Gamma_{Y_k,Z'}$ has the density $\bar{g}(z \mid y) := \int g(z \mid y,w)\, \Gamma_{W_k}(\ud w) > 0$ with respect to $\Gamma_{Y_k} \otimes \Leb$.
The inner integral in~\eqref{eq:bayes-joint} equals $\mu(\Asf \mid y,z)\, \bar{g}(z \mid y)$, so~\eqref{eq:bayes-joint} equals $\int_{\Bsf \times \Csf} \mu(\Asf \mid y,z)\, \Gamma_{Y_k,Z'}(\ud y,\ud z)$.
The rectangles $\Bsf \times \Csf$ 
generates $\B(\Xcal \times \Zcal')$, so this identity extends to all sets in $\B(\Xcal \times \Zcal')$, and gives the result.
\end{proof}

Fix $k \in \intbox{\dhormo}$. By Lemma~\ref{lemma:bayes-kernel}, it suffices to show that $\mu(\Bsf \mid y,\msmrlz_{0:\dhor}) = \pi\opt_k(\Bsf \mid y)$ for $\Bsf \in \B(\Ucal)$ and $y \in \Xcal$.
Using the structure of the HMM~\eqref{eq:hmm}, $(Y_k,W_k) = (y,w)$~\cite[Ch.~13.2]{bishop},
\begin{align}\label{eq:bayes-kernel-factorization}
g(z \mid y,w) = \gamma_{Z_{0:k} \mid Y_k}(z_{0:k} \mid y)\; \gamma_{Z_{k+1:\dhor} \mid Y_{k+1}}\big(z_{k+1:\dhor} \mid f(y,w)\big).
\end{align}
Substituting into~\eqref{eq:bayes-kernel}, the first factor cancels since it is positive, finite and independent of $w$.
By~\eqref{eq:duality-vf}, the second factor equals $\nval_{k+1}\, e^{-v_{k+1}(f(y,w))}$ when $z = \msmrlz_{0:\dhor}$, and $\Gamma_{W_k} = \pibar$ by~\eqref{eq:compatibility}. Henceby~\eqref{eq:pi-opt},
\begin{align*}
\mu(\Asf \mid y,\msmrlz_{0:\dhor}) = \frac{\int_{\Asf} e^{-v_{k+1}(f(y,w))}\, \pibar(\ud w)}{\int_{\Ucal} e^{-v_{k+1}(f(y,w'))}\, \pibar(\ud w')} = \pi\opt_k(\Asf \mid y), \qquad \Asf \in \B(\Ucal), y \in \Xcal,
\end{align*}
which proves~\eqref{eq:duality-opt-con}.

\textbf{(iii) Path measure.} 
Let $\bar{\Gamma}_{X_{0:\dhor}}$ (resp. $\Gamma\opt_{0:\dhor}$) denote the law of $\bar{X}_{0:\dhor}$ in~\eqref{eq:noise-dynamics} (resp. $X_{0:\dhor}$ in~\eqref{eq:MP} under $\pi\opt_{0:\dhormo}$).
Under $\pi\opt_{0:\dhormo}$ (resp. $\pibar_{0:\dhormo}$), the states $X_{0:\dhor}$ in~\eqref{eq:MP} (resp.~\eqref{eq:noise-dynamics}) is a Markov chain with transition kernels $\rho^{\pi\opt_k}$ (resp. $\rhobar$).
By Prop.~\ref{prop:kernel-one-step-prelim}(i), and \eqref{eq:pi-opt}, $\rho^{\pi_k\opt}(\ud x' \mid x) = (\npi_k(x))\inv e^{-v_{k+1}(x')}\, \rhobar(\ud x' \mid x)$, \; $x\in \Xcal$. Then 
\begin{align*}
\Gamma\opt_{X_{0:\dhor}}(\ud x_{0:\dhor}) = \prod_{k=0}^{\dhormo} \frac{e^{-v_{k+1}(y_{k+1})}}{\npi_k(y_k)}\, \bar{\Gamma}_{X_{0:\dhor}}(\ud x_{0:\dhor}) 
= e^{v_0(x_0)}\, \exp\Big(-\sum_{k=0}^{\dhor} c_k(x_k)\Big)\, \bar{\Gamma}_{X_{0:\dhor}}(\ud x_{0:\dhor}),
\end{align*}
where the last equality uses $\npi_k = e^{c_k - v_k}$ (Prop.~\ref{prop:dp}).
Recalling that $\Gamma_{Y_0} = \delta_{x_0}$ implies $\Gamma_{Y_{0:\dhor}} = \bar{\Gamma}_{X_{0:\dhor}}$, and applying~\eqref{eq:bayesian-smoothing-opt-measure},\eqref{eq:compatibility} gives the result.

\subsection{Proof sketch of Prop.~\ref{prop:kl-lq}}
\label{sec:app:kl-lq}
Using backward induction we show that~\eqref{eq:rde} holds by assuming it true for $k+1$ and showing it holds for $k$. The main algebraic tool is the completion of the square which is useful for evaluating the Gaussian integrals. 
Using Prop.~\ref{prop:dp} we show that~\eqref{eq:pi-opt-lq} holds for all $k$. 
Details are given in the Sec.~SM1 in supplementary material.

\subsection{Proof sketch of Prop.~\ref{prop:lqr}}
\label{sec:app:lqr}

Under Assn.~\ref{assn:lq} and Assn.~\ref{assn:lq2}, the HMM is linear and Gaussian, so its conditional laws are Gaussian and computed by the RTS smoother~\cite[Ch.~13.3.1]{bishop}.
Using Assn.~\ref{assn:lq2} (and Popov-Belevitch-Hautus (PBH) test for controllability), the covariance matrices $\Sigma^Y_{k|k-1}$ and $\Sigma^Y_{k|\dhor}$ are positive definite for $k \ge 1$.
For~\eqref{eq:duality-P}, the~\eqref{eq:bayes-kernel-factorization} and~\eqref{eq:duality-vf} give $\gamma_{Y_k \mid Z_{0:\dhor}} \propto \gamma_{Y_k \mid Z_{0:k-1}}\, e^{-v_k}$, and the result follow since $v_k$ is quadratic.
For~\eqref{eq:duality-K}, the~\eqref{eq:duality-opt-con} and Prop.~\ref{prop:kl-lq} give $\E{W_k \mid Y_k = y, Z_{0:\dhor} = \msmrlz_{0:\dhor}} = K_k\opt y$, whereas, for the Gaussian posterior, this given by$\Sigma^{W,Y}_{k|\dhor}(\Sigma^Y_{k|\dhor})\inv y$.
Details are given in the Sec.~SM2 in supplementary material.

\subsection{Proof sketch of Prop.~\ref{prop:enrts-bounds}}
\label{sec:app:enrts-bounds}

\paragraph{Upper bound~\eqref{eq:smoothing-bounds}}
By Cor.~\ref{cor:open-loop} and Prop.~\ref{prop:kl-lq}, 
$K_0\opt x_0$ is the smoothed mean of $W_0$ given by the RTS smoother, so $\mse(\Con,\text{OL})$ is the mean squared error of the EnRTS in approximating this mean.
The errors of the forward pass (the EnKF) are bounded first, by induction over $k$.
The forward pass (EnKF) is split into the prediction and update step, and the errors in the ensemble mean and covariance are recursively bounded using the errors at the previous step plus new sampling errors of order $d/N$ and $d^2/N$ obtained from the moments of the Gaussian and Wishart distributions.
The empirical smoother gains at each $k$ are bounded using Assn.~\ref{assn:numerical}.
The smoother recursion is unrolled backward in $k$ over $\dhor$ steps, and the forward errors are substituted to get~\eqref{eq:smoothing-bounds}. 
Details are given in the Sec.~SM5 of supplementary material.

\paragraph{Lower bound~\eqref{eq:mppi-bounds}}
Following~\cite[Eq.~(35)]{amir-2020}, the m.s.e.\ of MPPI is approximated by replacing the denominator in~\eqref{eq:alg-mppi} by its mean, 
and~\eqref{eq:mppi-bounds} is the lower bound on this approximation.
Both numerator and denominator in~\eqref{eq:alg-mppi} are Gaussian integrals and are evaluated using Prop.~\ref{prop:kl-lq}.
This expresses the approximation in terms of two Riccati difference equations, and it is shown they satisfy a certain Lowner ordering property. 
Using the ordering property in the solutions of the Gaussian integrals completes the proof.
Details are given in the Sec.~SM6 of supplementary material.

\section{Simulation details}
\label{sec:app:sim-details}

\subsection{Implementation details of IPS algorithm}
\label{sec:app:alg}
Consider the the augmented dynamics defined as $\Xcal \times \Ucal \ni (y,w) \mapsto f\aug(y,w) := (f(y,w), 0) \in \Xcal \times \Ucal$, and the augmented measurement model defined as 
$Z_k = h\aug_k(Y\aug_k) + V_k, \; k \in \intbox{\dhor}.$
The augmented process is given by $ \{ W\aug_{k} := \,(0, W'_{k+1}) \, \in \Xcal \times \Ucal \,:\, \; k \in \intbox{\dhormo}\},$
with $\{W_k' \in \Ucal : k \in \intbox{T}\}$ being an i.i.d. copy of $\{W_k : k \in \intbox{T}\}$.
This forms the augmented state model, and the EnRTS is applied to the augmented state.

The Alg.~SM3.1 in Sec.~SM3 of the supplementary material provides the pseudo-code for all three methods described in Sec.~\ref{sec:kl-alg}.

\subsection{Inverted pendulum on cart simulation}
\label{sec:app:kl-ivp}
The nonlinear model is taken from \cite[Chapter 3.2.1]{tedrake-notes}.
For the specification of the LQ cost, we first linearize the system about the
desired inverted equilibrium $(\pi,0,0,0)$.  
Note these are used only to obtain the LQR solution (for comparison) but not needed to
implement EnRTS.  The EnRTS calculates the control using the CG method. 
The associated $A$ and $B$ matrices, model parameters and the simulation parameters are in the Sec.~SM4 of supplementary material. 


\end{document}